\documentclass[
  aps,
  prapplied,
  reprint,
  floatfix,
  amsmath,
  amssymb,
  superscriptaddress,
  longbibliography
]{revtex4-2}

\usepackage{graphicx}
\usepackage{bm}
\usepackage{booktabs}
\usepackage{array}[=2016-10-06]
\usepackage{xcolor}
\usepackage[colorlinks=true,allcolors=blue]{hyperref}

\newcommand{\Th}{\ensuremath{{}^{229}\mathrm{Th}}}
\newcommand{\Thm}{\ensuremath{{}^{229\mathrm{m}}\mathrm{Th}}}
\newcommand{\CaF}{\ensuremath{\mathrm{CaF}_{2}}}

\begin{document}

\title{Hyperfine-mediated electronic readout of the
\texorpdfstring{\Th}{229Th} isomer in a solid-state nuclear clock}

\author{Lino M. C. Pereira}
\email{lino.pereira@kuleuven.be}
\affiliation{Quantum Solid-State Physics, KU Leuven,
Celestijnenlaan 200D, 3001 Leuven, Belgium}

\date{October 13, 2026}

\begin{abstract}
The \Th{} isomer has an unusually low energy that can be excited from the nuclear ground state using laser light. For compact frequency references based on this transition, the nuclear excitation has to be detected in the small active volume of a solid-state device. In this Perspective, we propose and evaluate a mechanism for electronic readout, in which the nucleus is probed through its hyperfine interaction with a paramagnetic defect in the solid. Since the nuclear ground state and the isomer have different spins and moments, they produce different electronic magnetic-resonance spectra. The isomer population could therefore be measured by electron paramagnetic resonance or, for a defect with a suitable optical cycle, by optically detected magnetic resonance. We examine the effects of crystal fields, electric-field gradients, and broadening, under conditions that are realistic for solid-state spin sensing. In addition, we find that exciting the nucleus with a selected energy that preferentially transfers population between certain nuclear sublevels, can give a larger electronic response per transferred nucleus than after complete redistribution. Based on these spectral and population requirements, we compare candidate sensing defects and the corresponding detection methods. A conceptual device, based on a fluoride optical resonator coupled to a superconducting microresonator, illustrates how nuclear excitation and electronic detection could be implemented in practice. Finally, we discuss the first experiments needed to establish electronic readout of the nuclear state.
\end{abstract}

\keywords{thorium-229, nuclear clock, hyperfine interaction, paramagnetic defects,
EPR, ODMR, solid-state quantum sensing}

\maketitle
\raggedbottom

\section{Introduction}
\label{sec:motivation}

The low excitation energy of the \Th{} isomer allows a
nuclear transition to be addressed with laser light, motivating proposals
for trapped-ion and solid-state nuclear clocks
\cite{PeikTamm2003,Rellergert2010,Campbell2012,Kazakov2012,Peik2021,Beeks2021}.
In the solid-state approach, many nuclei can be interrogated at once, in an
environment that can be tailored by materials growth and device
fabrication.  In both approaches, the quantity to be measured is the
population that the interrogation laser has transferred to the isomer.
This has to be done with sufficient sensitivity, and with an acceptable
perturbation of the nucleus.

Direct optical detection has been the basis for recent progress.
Radiative decay of \Thm{} was observed in wide-band-gap crystals
\cite{Kraemer2023}, followed by resonant laser excitation in Th-doped
\CaF{} and $\mathrm{LiSrAlF}_{6}$ \cite{Tiedau2024,Elwell2024}.
The nuclear resonance has since been linked to an optical atomic clock by
frequency-comb spectroscopy, which also resolved its quadrupole structure
\cite{Zhang2024}.  Measurements of temperature sensitivity and frequency reproducibility have quantified how the crystal environment affects the transition
\cite{Higgins2025,Ooi2026}.  Continuous-wave (CW) absorption
spectroscopy and solid-state frequency references operated with feedback
have also been reported \cite{Morawetz2026,DeCol2026,Huang2026}.
Fluorescence and absorption thus provide demonstrated approaches to nuclear-state detection against which complementary methods can be assessed.

Which of the two is more sensitive depends on the sample geometry and on
the addressed population.  Collection of the nuclear fluorescence
benefits from a large excited population and a large collection solid
angle.  Absorption requires a sufficient optical depth and a stable
vacuum-ultraviolet (VUV) transmission.  These conditions can be difficult to meet in an integrated device with a small active volume.
Electronic spins, on the other hand, have been measured in very small
volumes: the magnetic resonance of individual defects by confocal
microscopy \cite{Gruber1997}, small spin ensembles inductively with
microwave microresonators \cite{Bienfait2016}, and single ions optically
in nanophotonic cavities \cite{Kindem2020}.  Since miniaturized solid-state nuclear frequency references have been proposed \cite{Kraemer2026Nanophotonic}, these spin measurements motivate examining defect-based readout in such devices.  Note that sampling fewer
nuclei also reduces the total signal.

\begin{figure*}[t]
\includegraphics[width=\textwidth]{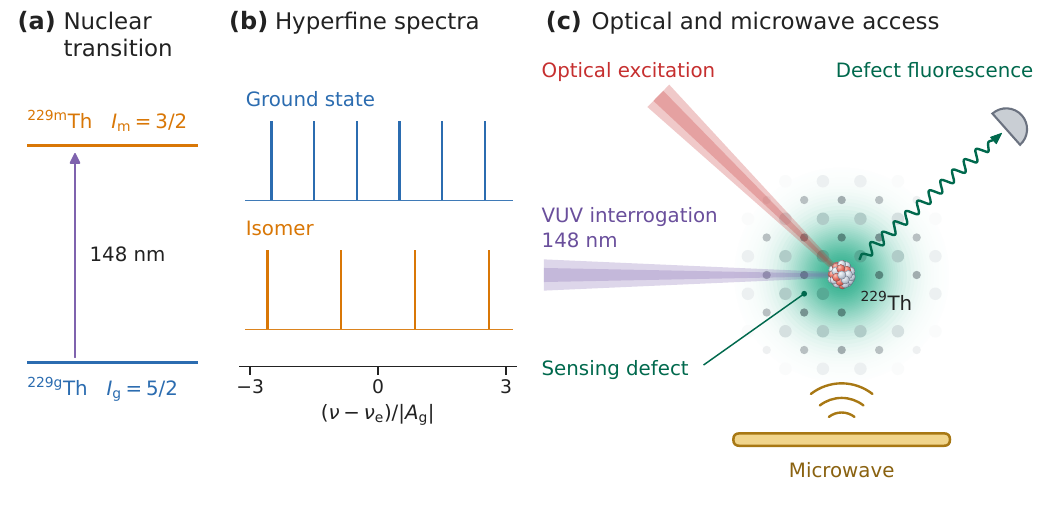}
\caption{Principle of localized hyperfine-mediated electronic readout.
(a) The 148-nm transition between the $I_{\mathrm{g}}=5/2$ nuclear ground
state and the $I_{\mathrm{m}}=3/2$ isomer.  (b) Idealized first-order
hyperfine patterns for an effective $S=1/2$ defect in the high-field limit.
(c) Optical implementation in a selected crystal microvolume: the VUV field
interrogates the nucleus, microwaves drive the spin resonance of the
sensing defect, and optical excitation of the defect together with
collection of its fluorescence provides the electronic readout.
The electronic density, crystal geometry, and optical-beam colors are
illustrative.}
\label{fig:principle}
\end{figure*}

Such a population measurement could be provided by a paramagnetic defect
through its hyperfine interaction (HFI) with Th.  The electron can be
localized on Th, or on a nearby defect coupled to it.  In both cases,
the HFI depends on the nuclear spin and magnetic moment, which change
when the nucleus is excited by the VUV field at approximately 148~nm.
As a result, the electronic magnetic-resonance spectrum can be different
for the nuclear ground state and the isomer. The electronic response could then provide an indirect measure of the nuclear population
[Fig.~\ref{fig:principle}], provided that the ground-state and isomer
signatures remain distinguishable in the crystal and that the
measurement does not perturb the nucleus more than the intended use
allows.

The sensitivity to the nuclear state that this approach requires has
already been established in ionic spectroscopy.  The nuclear ground state and
the isomer of recoil-produced \Th$^{2+}$ ions were distinguished via
their electronic hyperfine patterns, from which the nuclear moments of
the isomer were also determined \cite{Thielking2018}.  With trapped
\Thm$^{3+}$ ions, a long-lived isomer was found to coexist with a
paramagnetic configuration \cite{Yamaguchi2024}.  Precise measurements on \Th$^{3+}$ in its nuclear ground state provide the free-ion hyperfine reference values \cite{Zitzer2025}.  In solids, an example of nuclear-spin readout
via the hyperfine coupling is that of the nitrogen-vacancy center in
diamond, whose own nitrogen nuclear spin was read out in a single shot
\cite{Neumann2010}.  Note, however, that in that experiment the electron
spin only had to distinguish projections of a single nuclear spin,
whereas for \Th{} in a solid the electronic spectrum would have to
distinguish two nuclear states with different spins and moments, despite
crystal-field effects and broadening, and with the isomer preserved
during detection.  As for how the spectral difference can be measured,
this depends on the electronic properties of the defect: electron paramagnetic resonance (EPR) measures microwave absorption or dispersion without requiring optical emission \cite{SchweigerJeschke2001}, whereas in
optically detected magnetic resonance (ODMR) the spin transitions are
accessed through their effect on an optical signal \cite{Gruber1997}.

Apart from the population readout, an electronic signal that is specific
to one defect could also tell us which local environments contribute to
the nuclear spectrum, and how long the isomer survives in each of them.
In \Th{}:\CaF{}, for example, there are several proposals for how the
charge of Th is compensated \cite{Dessovic2014}, and X-ray absorption
measurements on grown crystals support predominantly tetravalent Th at
Ca sites, charge-compensated by nearby fluorine interstitials
\cite{Takatori2025}.  Suppose now that exciting a resolved nuclear line
changes the EPR or luminescence signal of an identified defect.  The
nuclear line would then be linked to that defect, and the
isomer-dependent signal could be followed after excitation to probe the
isomer lifetime in that environment (the charge stability and optical properties of the defect being characterized in separate measurements).  In other words, electronic spectroscopy could help to
identify and characterize the defects that contribute to the clock
signal, even when that signal is measured by nuclear fluorescence or
absorption.

In addition, we show that tuning the laser to a resolved nuclear line can
still change the electronic spectrum when the electronic hyperfine lines
are too broad to be resolved individually.  The laser transfers
population from selected ground-state sublevels to the isomer sublevels
that this line connects them to and, if this distribution persists during readout, the electronic signal per transferred nucleus can be larger
than after complete redistribution among the nuclear sublevels.
Moreover, since the electronic signal can be measured while the nuclei
remain in the isomer, repeated measurements are possible in principle,
with the number of useful probes limited by isomer survival during
probing and by the dynamics of the sensing spin.

In the following, we start by calculating how broadening and selective
excitation change the signal for a given electronic spectrum. We then
compare candidate sensing defects and use a conceptual device based on
a fluoride resonator to illustrate how the signal could be measured.
Finally, we outline the first experiments needed to establish the
electronic response to nuclear excitation and to calibrate it against
the transferred isomer population.

\section{Hyperfine-mediated electronic readout}
\label{sec:mechanism}

The nuclear state affects both the energies of the coupled electron--nuclear
levels and the transition strengths between them.  For a defect with
electronic spin $\bm{S}$, these effects can be described by an effective
Hamiltonian for nuclear state $n\in\{\mathrm{g},\mathrm{m}\}$
\cite{SchweigerJeschke2001,StollSchweiger2006},
\begin{equation}
\begin{split}
\frac{\mathcal{H}_{n}}{h}={}&\frac{\mu_{\mathrm{B}}}{h}
\bm{B}\!\cdot\!\bm{g}\!\cdot\!\bm{S}
-\frac{\mu_{\mathrm{N}}}{h}g_n\bm{B}\!\cdot\!\bm{I}_n
+\bm{S}\!\cdot\!\bm{A}_n\!\cdot\!\bm{I}_n\\
&+\bm{I}_n\!\cdot\!\bm{Q}_n\!\cdot\!\bm{I}_n
+\frac{\mathcal{H}_{\mathrm{ZFS}}}{h}.
\end{split}
\label{eq:hamiltonian}
\end{equation}
The first two terms describe the electronic and nuclear responses to the
applied magnetic field, while $\bm{A}_n$ and $\bm{Q}_n$ describe the
magnetic hyperfine interaction and the interaction of the nuclear electric
quadrupole moment with the local electric-field gradient (EFG), respectively.
The spin operators are dimensionless and both tensors are expressed in
frequency units.  For $S>1/2$, electronic zero-field splitting is included
through $\mathcal{H}_{\mathrm{ZFS}}$.  A crystal-field doublet can also
be described by an effective $S=1/2$ (with $\bm{g}$ and $\bm{A}_n$
depending on the states that form the doublet), as long as the other
crystal-field states remain sufficiently separated over the temperature
and field range of the measurement.

Upon nuclear excitation, the spin, the magnetic moment, and the
quadrupole moment of the nucleus change, even when the electronic
orbital and the local atomic arrangement remain nearly unchanged.  For
the same electronic wavefunction, $A_n\propto\mu_n/I_n$ (approximately), so the ratio $A_{\mathrm m}/A_{\mathrm g}$ of the magnetic hyperfine constants can
be estimated from the measured nuclear moments \cite{Thielking2018}.
The change in the nuclear charge distribution can shift electronic
transitions as well.  Here, we first focus on the magnetic-dipole interaction, with which we construct a reference spectrum and relate
population transfer to an electronic observable (the quadrupole
interaction and broadening are considered in
Sec.~\ref{sec:resolvability}).

Consider an effective $S=1/2$ defect with isotropic hyperfine coupling and
negligible quadrupole mixing.  When the electronic Zeeman splitting is large
compared to the magnetic hyperfine interaction, the leading electronic
transitions preserve the nuclear projection $m_I$ and occur at
\begin{equation}
\nu_n(m_I)\simeq\nu_{\mathrm{e}}+A_nm_I,
\qquad m_I=-I_n,\ldots,+I_n.
\label{eq:positions}
\end{equation}
Each nuclear projection therefore gives one line, i.e. the
$I_{\mathrm{g}}=5/2$ ground state gives six principal components,
and the $I_{\mathrm{m}}=3/2$ isomer gives four. The nuclear moments inferred from ionic spectroscopy give a signed
hyperfine coupling ratio $A_{\mathrm{m}}/A_{\mathrm{g}}=-1.73\pm0.25$
\cite{Thielking2018}. Adjacent lines of a multiplet are separated by
$\lvert A_n\rvert$, so the isomer lines are spaced more widely than the ground-state lines by a factor equal to the magnitude of this ratio (central value $1.73$) [Fig.~\ref{fig:principle}(b)].

To illustrate the frequency scale, we use the free-ion \Th$^{3+}$
$5F_{5/2}$ hyperfine constant of 82 MHz \cite{Zitzer2025}.  Note that
in the ion this constant multiplies $\bm I\cdot\bm J$ with $J=5/2$, and that projection onto a crystal-field doublet generally changes the effective coupling and makes it anisotropic.  This value is therefore used here only as
a common scale for the $S=1/2$ model examples, i.e. for a specific
sensing defect one would use its measured coupling tensor instead.  The
nuclear inputs, and the defect properties that are needed to apply this
reference in a solid, are listed in Table~\ref{tab:inputs}.

\begin{table*}[t]
\caption{Quantities used to connect the ionic hyperfine reference values to an
illustrative solid-state defect (the free-ion frequency only provides
the model scale).  For a selected center, one would instead use its
measured $A$, $Q$, $\bm{g}$, linewidth, and detection parameters.
$\Gamma$: full width at half maximum of an electronic component.}
\label{tab:inputs}

\begin{ruledtabular}
\begin{tabular}{@{}>{\raggedright\arraybackslash}p{0.22\textwidth}>{\raggedright\arraybackslash}p{0.28\textwidth}>{\raggedright\arraybackslash}p{0.42\textwidth}@{}}
Quantity & Role & Status \\
\hline
$I_{\mathrm{g}}=5/2$, $I_{\mathrm{m}}=3/2$
& Number of components in the first-order model & Established nuclear spins \\
$A_{\mathrm{m}}/A_{\mathrm{g}}=-1.73\pm0.25$
& Signed hyperfine coupling ratio & Inferred from ionic nuclear-moment measurements
\cite{Thielking2018}; common electronic wavefunction assumed \\
$\lvert A_{\mathrm{g}}\rvert=82$ MHz
& Illustrative conversion to frequency units & Free-ion
\Th$^{3+}$ $5F_{5/2}$ constant \cite{Zitzer2025}; effective crystal-doublet
couplings require projection and measurement \\
$\Gamma/\lvert A_{\mathrm{g}}\rvert$
& Component broadening relative to line spacing & Defect- and protocol-dependent \\
$\bm{g}$, $\bm{A}$, $\bm{Q}$, sites, orientations
& Physical solid-state spectrum & To be determined for a specific defect \\
Calibrated detector response
& Signal per transferred nucleus and measurement noise &
To be measured for the selected optical or microwave detection protocol \\
\end{tabular}
\end{ruledtabular}

\end{table*}

The multiplets give the frequencies at which electronic transitions can
occur, whereas the intensity of each line depends on its transition strength and on the populations of the states that it connects.  Since, in the clock measurement proposed
here, the laser is tuned to a specific nuclear branch (i.e. a resolved
line of the nuclear transition), nuclear excitation changes these
populations selectively: the transfer is concentrated among the electron--nuclear eigenstates connected by that line, and what the
interrogation prepares is thus a restricted distribution over the
sublevels (the weights being given by the polarization, the transition
strength, and the initial occupation).  Note that, because transitions
may be degenerate, a spectrally isolated branch does not necessarily
correspond to a unique pair of states.  Moreover, in an ensemble, the
overlapping spectral weight from different sites or orientations must
also be included.  For a full model of the electronic signal one
therefore needs the entire prepared distribution, as well as how it
subsequently relaxes.

For fixed sublevel distributions within a defect class, a calibrated
ensemble spectrum can be written as
\begin{equation}
S_{\mathrm{obs}}(x,t)=N_{\mathrm{g}}(t)s_{\mathrm{g}}(x)
+N_{\mathrm{m}}(t)s_{\mathrm{m}}(x)+S_{\mathrm{bg}}(x),
\label{eq:ensemble}
\end{equation}
where $x$ is the scanned field or frequency, $s_n$ is the response per
nucleus in state $n$, and $N_n$ is the population of that state.  The
background $S_{\mathrm{bg}}$ includes contributions from other centers and from the apparatus.  For example, in optical readout of Th-doped \CaF{} there
can be light from photoluminescence and radioluminescence even without
resonant nuclear excitation \cite{Stellmer2015}, which is why measuring
this background independently helps to isolate the change in the optical
signal caused by nuclear population transfer.

In Eq.~(\ref{eq:ensemble}), the distribution over the sublevels of each
nuclear state is taken as fixed, which no longer holds if the
interrogation itself changes it.  The response is then written per
sublevel and, to linear order, the change in the detector observable $X$
is
\begin{equation}
\Delta X=\sum_b\Delta N_{\mathrm{m},b}x_{\mathrm{m},b}
       +\sum_a\Delta N_{\mathrm{g},a}x_{\mathrm{g},a}.
\label{eq:state_response}
\end{equation}
Here, $x_{n,a}$ is the response per occupied sublevel (for the detection
protocol that is actually used).  By population conservation,
$\sum_b\Delta N_{\mathrm{m},b}=-\sum_a\Delta N_{\mathrm{g},a}$,
although the depleted fraction can be too small to be resolved. %
Note that the coefficients of the two nuclear states are in general
different, i.e. equal population changes do not imply equal changes in
the signal, and that for ODMR they also depend on the spin-dependent
optical cycle.

For the equally weighted reference spectra that we consider below, the
integrated electronic signal per nucleus is the same in the ground state
and in the isomer.  A transferred nucleus then removes a given area from
the ground-state pattern and adds the same area to the isomer pattern,
and the total area does not change.  What changes is the shape of the
spectrum, and there are several ways to measure it: scanning the
spectrum, monitoring selected frequency windows, or taking a weighted
difference between spectral regions.

\section{Spectral distinguishability and selective nuclear preparation}
\label{sec:resolvability}

Broad electronic lines can wash out the differences between the
ground-state and isomer spectra.  In this section, we examine how much
of the difference survives as the electronic hyperfine lines broaden and
overlap.  We first compare the two spectra for equally weighted nuclear
sublevels (i.e. for populations distributed evenly within each nuclear
manifold), without and then with quadrupole mixing.  We then turn to
excitation on a resolved nuclear line, in which case population is transferred preferentially between selected sublevels, and the relative
intensities of the electronic lines change accordingly.  As shown below,
the change in the electronic spectrum per transferred nucleus can then
be larger (provided that the prepared sublevel distribution persists during readout), i.e. a smaller population transfer can be detected for
the same readout noise.

\subsection{Spectral distinguishability and broadening}

As reference spectra for the ground state and for the isomer, we take
equal-weight Gaussian components at the positions of
Eq.~(\ref{eq:positions}), with the broadening expressed as
$\gamma=\Gamma/\lvert A_{\mathrm{g}}\rvert$ (i.e. the component full
width at half maximum relative to the ground-state line spacing), so
that no value has to be assumed for the hyperfine constant of a defect
that has yet to be identified.  Table~\ref{tab:inputs} lists the
measured nuclear inputs separately from these illustrative choices, and
the model and its numerical implementation
are described in Supplemental Secs.~\ref{sec:s_hamiltonian} and \ref{sec:s_overlap}.

We quantify the separation of the two spectra through their normalized overlap,
\begin{equation}
\rho=\frac{\langle s_{\mathrm{g}},s_{\mathrm{m}}\rangle}
{\lVert s_{\mathrm{g}}\rVert_2\lVert s_{\mathrm{m}}\rVert_2},
\qquad q=\sqrt{1-\rho^2}.
\label{eq:q}
\end{equation}
The overlap $\rho$ measures how closely one spectrum can be reproduced by
rescaling the other (nearly proportional spectra have $\rho\simeq1$ and
$q\simeq0$).  To see why $q$ is the relevant quantity, consider a fit in
which the ground-state amplitude is not known and the two spectral
amplitudes are fitted together: the part of the isomer spectrum with the
same shape as the ground-state spectrum can then be absorbed into the
fitted ground-state amplitude, and what cannot be absorbed has norm
$q\lVert s_{\mathrm m}\rVert_2$ (for independent, equal-variance noise).
Note that $q$ only measures how distinct the two spectral shapes are
under these fitting assumptions, whereas the population sensitivity
depends, in addition, on the spectral norm (which changes with
broadening) and on the detector noise.  If frequency drift, linewidth
changes, or additional backgrounds are also allowed for in the fit,
there are further correlations between the fitted parameters, to an
extent that depends on the detected profile (in field-modulated EPR,
often a derivative of absorption \cite{SchweigerJeschke2001}).

The case of several defect configurations contributing to the spectrum
is similar: although their signals simply add, the amplitudes can be
separated only to the extent that the individual responses remain
distinguishable, both from each other and from changes in the dominant
ground-state signal.  Such changes (shifts or intensity changes of the
dominant lines) occur, for example, when the field or temperature varies, and
they can mimic the spectral response to nuclear population transfer.
Ground-state reference spectra measured at different fields and
temperatures would show how the dominant lines respond. Recording the field and temperature during readout would help account for these changes in the fit.

\begin{figure*}[!t]
\includegraphics[width=0.98\textwidth]{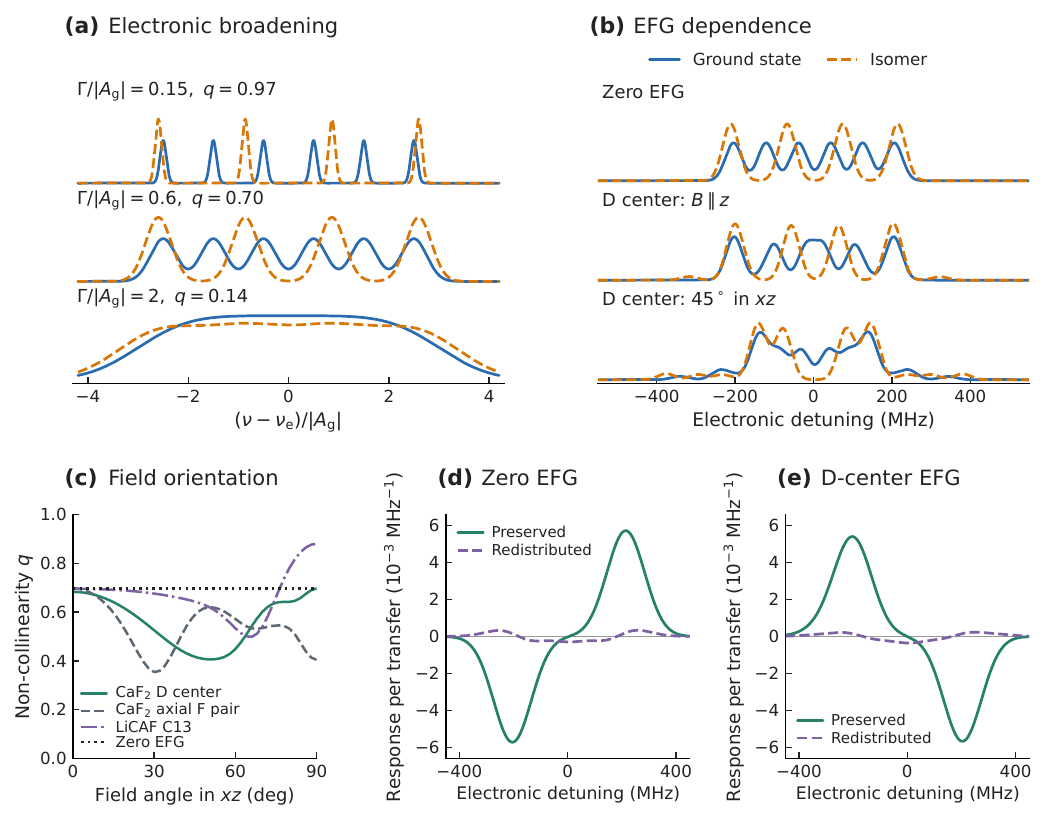}
\caption{Electronic hyperfine signatures and the response to resolved
nuclear interrogation.  (a) Broadening of the zero-EFG multiplets in
Fig.~\ref{fig:principle}(b); each ground/isomer pair has a common display
scale.  (b) Electronic spectra for the nuclear ground state and isomer,
calculated by diagonalizing the spin Hamiltonian and normalized
individually to unit area. The top row shows the zero-EFG reference.
The middle and bottom rows use the measured EFG of the \CaF{} D center,
with the magnetic field along the principal $z$ axis and tilted by
$45^\circ$ from that axis in the $xz$ plane, respectively.  (c) Orientation dependence of
$q$ for the D-center EFG, an axial F-interstitial pair in \CaF{}, and
compensation model C13 in LiCaAlF$_6$ (LiCAF); the dotted line marks the
zero-EFG value.  (d,e) Signed response per transferred nucleus for
(d) zero EFG and (e) the D-center EFG.  The two curves in each panel are
for laser-prepared populations preserved until readout and
for complete nuclear-sublevel redistribution; both panels have the same
scale, and the response contains isomer growth as well as ground-state
depletion.  Panels (b--e) use $S=1/2$,
$g=2$, $B=0.35$ T, $A_{\mathrm g}=82$ MHz, and
$A_{\mathrm m}/A_{\mathrm g}=-1.73$, with electronic FWHM 49.2 MHz
in (b,c) and 164 MHz in (d,e).  The lower electronic branch is occupied
and the upper branch is empty.  See Supplemental
Secs.~\ref{sec:s_efg} and \ref{sec:s_selected} for the EFG inputs,
the one-photon M1 preparation, and the common normalization of the
electronic matrix elements.}

\label{fig:resolvability}
\end{figure*}

The examples in Fig.~\ref{fig:resolvability}(a) show three degrees of spectral
separation.  At $\gamma=0.15$, the individual components are well resolved
and $q=0.97$, while at $\gamma=0.60$ they overlap but the combined line
shapes are still substantially different ($q=0.70$), and at
$\gamma=2.00$ the two spectra approach the same envelope ($q=0.14$).
In other words, the components do not all have to be resolved for the
two populations to be discriminated, although for strong broadening the
separation of the two amplitudes eventually depends strongly on noise
and drift.

That the two envelopes approach each other for broad lines is a
consequence of the multiplets having comparable spans, i.e.
$5\lvert A_{\mathrm{g}}\rvert$ for the ground-state positions and
$3\lvert A_{\mathrm{m}}\rvert\simeq5.19\lvert A_{\mathrm{g}}\rvert$
for the isomer positions (central nuclear-moment ratio).  With a common
broadening, the differences in their internal distributions are
progressively washed out.  Note that anisotropy and quadrupole mixing
can of course change this comparison.
The same trend is found for Gaussian, Lorentzian, and pseudo-Voigt
component shapes, the overlap at a given width being largest for the
Lorentzian (longer tails), and for broad lines $q$ varies appreciably
when the moment ratio is varied within its uncertainty (Supplemental
Fig.~\ref{fig:s_robustness}).

A low $q$ means that most of the isomer signal can be reproduced by
rescaling the ground-state spectrum, making the two populations hard
to separate in a CW measurement. On the other hand, a pulsed
measurement can probe how the hyperfine interaction (which depends on
the nuclear state) changes
the phase of the sensing spin or modulates its spin echo. The
sensitivity then depends on how much the spin evolution differs between
the two nuclear states over the available coherence time; this is
discussed in more detail in Sec.~\ref{sec:architectures}.

\subsection{Quadrupole interactions and orientation}

Extending the reference model to low-symmetry environments requires
including the local EFG, whose presence has been established by nuclear
quadrupole spectroscopy of \Th{} in \CaF{}
\cite{Zhang2024,Higgins2025,Hiraki2026Mossbauer}.  Absorption measurements
distinguish a nearly zero-EFG center from a strongly split center,
conventionally labeled D \cite{Morawetz2026}.  For the latter,
$Q_{\mathrm{g}}V_{zz}=335.32(2)~e\,\mathrm{b\,V\,\mathring{A}^{-2}}$
and $\eta_Q=0.57183(9)$, corresponding to
$C_{Q,\mathrm{g}}=Q_{\mathrm{g}}V_{zz}/h = 811$ MHz and a
quadrupole span of the nuclear ground-state sublevels of approximately
389 MHz.  Here $Q_n$ is
the nuclear quadrupole moment, including its charge; its relation to the
frequency-valued tensor $\bm Q_n$ is given in Supplemental Sec.~\ref{sec:s_efg}.
The coupling constant sets the scale of the nuclear quadrupole
interaction, whereas the span is the frequency difference between the
highest and lowest ground-state nuclear sublevels (for the quadrupole
Hamiltonian alone). Note that both are nuclear energy scales, i.e. they
are distinct from the linewidth of an electronic hyperfine component.  Spatial variations of the EFG also contribute to the nuclear
inhomogeneous linewidth in \Th{}:\CaF{} \cite{Li2026EFGDisorder}.

The effect of this quadrupole interaction on EPR depends on whether the
nuclear projection remains a good quantum number.  In the secular limit, with an axial EFG parallel to the magnetic field,
the quadrupole interaction shifts the initial and final levels of an
electronic transition by the same amount when $m_I$ is preserved.
Since the transition frequency is given by the energy difference between
the two levels, this common shift cancels.  An oblique field or a nonzero asymmetry can mix the nuclear projections and thus change both the positions and the strengths of the
electronic transitions.  Note that the electronic high-field limit alone
does not justify neglecting this mixing, since the electron Zeeman
splitting can be large compared to the electronic hyperfine corrections
with the field still being small on the nuclear quadrupole scale.  Both
regimes are described by
diagonalizing Eq.~(\ref{eq:hamiltonian}).

EPR measurements on $^{235}\mathrm{U}^{5+}$ in alkali fluorides
have probed this quadrupole-dominated regime \cite{Lupei1977}. For
\Th{}, coupling an $S=1/2$ electron spin to the nuclear ground
state ($I_{\mathrm{g}}=5/2$) gives 12 electron--nuclear states, while
coupling it to the isomer ($I_{\mathrm{m}}=3/2$) gives eight.  Since the
two nuclear states differ in both magnetic dipole and electric
quadrupole moment, the two manifolds have different splittings and
different magnetic-field dependences.  The spectra of the nuclear ground
state and of the isomer can thus still differ (in transition frequencies
and in strengths), also when quadrupole mixing changes which electronic
transitions carry intensity.

For the illustrative calculations, we take the measured D-center EFG
together with EFGs calculated for representative Th environments
\cite{Dessovic2014,Pimon2020MgF2,Pimon2026LiCAF}.  Most of these
calculations concern closed-shell Th$^{4+}$, and introducing a sensing
electron can alter the local charge distribution (and hence the EFG), so
we treat these EFGs as representative inputs and keep the magnetic
hyperfine coupling fixed across the calculations.  In this way, we
isolate the effect of the quadrupole symmetry and the field orientation
on the distinction between the ground-state and isomer spectra
[Fig.~\ref{fig:resolvability}(b,c)].

For the D-center EFG, the ground-state and isomer spectra remain
appreciably different with the magnetic field along the principal $z$
axis, but can overlap more strongly when the field is tilted
[Fig.~\ref{fig:resolvability}(b)], while the axial fluoride configuration
and the asymmetric LiCAF example show different angular trends
[Fig.~\ref{fig:resolvability}(c)].  Which field direction to choose is
therefore a matter of the symmetry of the EFG, and not only of its
magnitude.  In a single crystal there is the additional complication
that a field along the principal axis of one defect orientation can be
oblique to that of another. The ensemble contrast depends on the combined spectra of the occupied orientations, each weighted by its population and detection efficiency.  The EFG parameters
and transition strengths used in these
calculations are given in Supplemental Sec.~\ref{sec:s_efg}.

\subsection{Selective nuclear preparation}

The comparisons above give equal weight to all sublevels of a nuclear
manifold, i.e. they describe population changes that are
distributed equally among the sublevels. In that case, the gain in
isomer signal and the loss of ground-state signal follow the two
multiplet envelopes shown above and, as broadening makes these
envelopes more alike, the two contributions increasingly cancel.
However, excitation on a resolved nuclear line produces a different
distribution, since the laser removes population
from the ground-state sublevels connected by that line and adds it to
the corresponding isomer sublevels. If the prepared populations persist
during readout, the loss and the gain are concentrated in the
electronic lines of those sublevels (which can lie in different parts
of the spectrum), so that less of the change cancels.
Figures~\ref{fig:resolvability}(d,e) compare this response with the
limit of complete redistribution within each nuclear manifold. Note
that the two curves in each panel use the same transition-strength
normalization, so that they compare the electronic response for the
same number of transferred nuclei.

In both the zero-EFG and D-center examples, compared to complete
sublevel redistribution, preserving the laser-prepared sublevel
distribution gives a much larger change in the electronic spectrum per
transferred nucleus. Supplemental
Sec.~\ref{sec:s_selected} quantifies this difference for
representative cases through the norm of the spectral change that
remains after allowing for an unknown common ground-state amplitude.
This norm is approximately four times larger at electronic FWHM
49.2 MHz and 13--18 times larger at 164 MHz (for independent,
equal-variance noise, these ratios are also the gains in
signal-to-noise ratio for estimating a given transferred fraction). The
gain is larger at the larger linewidth because the redistributed
response cancels more completely as the two envelopes become alike,
whereas the preserved response remains concentrated in separate
features.  Since these ratios concern the linear response per
transferred nucleus, the gain already applies to weak excitation, i.e.
it does not rely on separately resolving the depletion of the entire
ground-state ensemble. The zero- and nonzero-EFG cases that we
considered give comparable electronic responses, showing that the gain
from sublevel preparation persists in these quadrupole-split examples.

Which electronic lines carry the population-transfer signal is
determined by the prepared nuclear distribution, but how intense they
are also depends on the population imbalance between the two electronic
spin branches (in Fig.~\ref{fig:resolvability}, the lower electronic
branch is occupied and the upper branch is empty).  The nuclear sublevel
distribution and the electronic polarization thus enter the signal
calculation as separate inputs, and they can evolve on different
timescales: with electronic relaxation, the signal can change while the
nuclear distribution remains restricted (the case considered in Sec.~\ref{sec:operation}), whereas
with nuclear redistribution the prepared response approaches the fully redistributed one.  Apart from these population dynamics, the signal
obtained from a given interrogation depends on the excitation strength
and on the number of surviving isomers.

For the gain from selective preparation, retention is essential, i.e.
the nuclear sublevels must mix slowly compared to the combined delay and
readout duration (note that, during extended interrogation,
redistribution acts already while the excited population builds up).
One mixing mechanism is
provided by phonon-induced fluctuations of the EFG \cite{Kazakov2012}.
Additional channels can be opened, through the coupled
electron--nuclear states, by electronic spin relaxation, optical
cycling, and charge conversion.  In the predominantly longitudinal
hyperfine limit, electronic relaxation can preserve the nuclear
projection, and a thermal electronic readout is then possible while the
nuclear distribution remains restricted.  Phonon-driven relaxation can
be suppressed by cooling, while field orientation and probe conditions influence electron-mediated mixing.

Whether the prepared distribution is indeed preserved is an experimental
question, which can be addressed by measuring the electronic response
as a function of temperature, of the delay after excitation, and of the
probe power and duration.  From such measurements one would obtain the
time during which the contrast gained from selective excitation persists. This timescale limits how long one can wait before readout and how long one can probe while preserving the extra contrast. An independent measurement of the total isomer population would help distinguish a reduction in contrast caused by sublevel redistribution from loss of isomers through decay or probing.

When interpreting this time dependence, a drift of the ground-state
spectrum has to be distinguished from changes in the prepared
population.  The reason is that an isomer line, even if far from the
ground-state line that the laser depletes, can still overlap other
ground-state lines, so that part of the population-transfer signal can
be mimicked by small changes in the intensity or position of those
lines.  One such change, namely a variation of the overall amplitude of
the ground-state spectrum, is allowed for in the gains quoted above.  In
Supplemental Sec.~\ref{sec:s_selected}, we also examine what happens
to the inferred gain (i) if individual ground-state amplitudes can vary
independently, in which case much less of the response survives the fit,
and (ii) if the prepared nuclear populations partially redistribute.
Experimentally, on- and off-resonance spectra taken at each delay,
together with monitoring of the magnetic field, can constrain these
background changes, and the uncertainty of the inferred isomer
population can be estimated by including the measured noise (and its
correlations) in the spectral fit.

\section{Candidate defect architectures}
\label{sec:architectures}

\begin{figure*}[t]
\includegraphics[width=\textwidth]{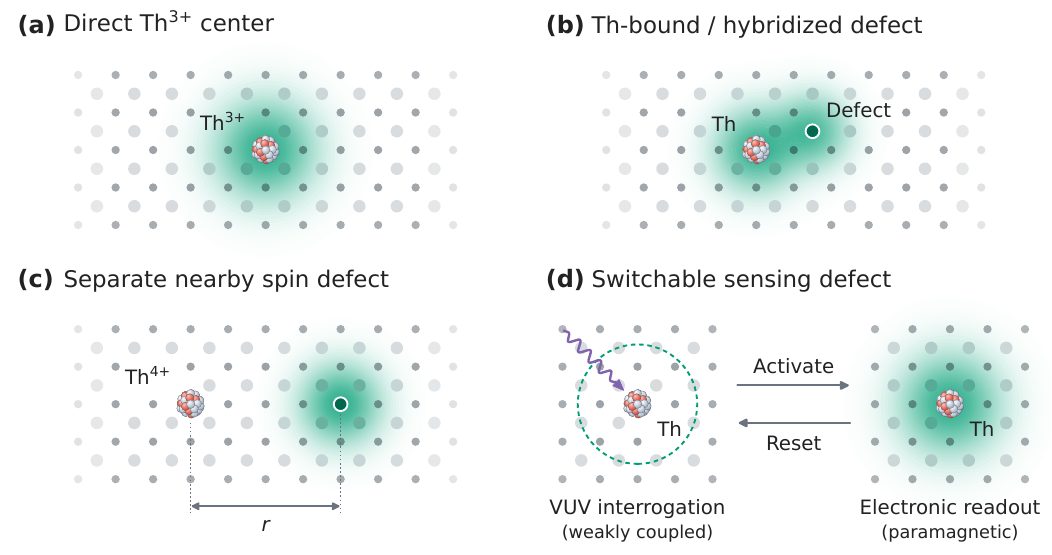}
\caption{Candidate sensing-defect configurations.  (a) Direct Th$^{3+}$
center with electronic density on Th.  (b) Th-bound or hybridized electronic
state, with electronic density shared between Th and a nearby defect
(e.g. a vacancy, interstitial complex, or neighboring ion).  (c) Spatially separate spin defect coupled primarily through
the magnetic dipolar interaction; $r$ denotes the separation from Th.
(d) A sensing defect switched from a weakly coupled configuration during
nuclear interrogation to an active paramagnetic configuration for electronic
readout, followed by reset; switching can be combined with the preceding
spatial configurations. Activation changes the electronic state of the sensing defect. The
green regions illustrate electron localization, and the dashed outline in
(d) marks the sensing state before activation.}
\label{fig:architectures}
\end{figure*}

As discussed in the preceding section, a sensing defect must provide
distinguishable electronic responses for the two nuclear states and
preserve a sufficient isomer population until readout.  For the contrast
gained from selective excitation, the prepared sublevel distribution
must, in addition, survive until readout (at least in part).  Whether a
given defect meets these spectral and population requirements is a
matter of where its electron is localized relative to Th, since it is
the wavefunction that determines the hyperfine coupling and the states
available for detection.  The host and the charge-compensation
environment also play a role, since they govern how Th is incorporated
and how stable the sensing state is under VUV interrogation.
Figure~\ref{fig:architectures} and Table~\ref{tab:architectures} compare
the main possibilities for sensing-defect configurations in terms of coupling relative to broadening,
the population accessible to a calibrated detector, retention of the
prepared distribution, and nuclear state survival under the readout conditions. For each spatial arrangement, the accessible transitions determine whether optical collection or microwave detection can be used.
Electrical detection of spin-dependent carrier capture is another possibility, as demonstrated
for coupled electron--nuclear states of phosphorus donors in silicon
\cite{McCamey2010}.

In the following, we consider three spatial arrangements
[Fig.~\ref{fig:architectures}(a--c)]: (i) an electron localized mainly
on Th, (ii) an electron shared between Th and a nearby defect, and
(iii) a spatially separate spin coupled to the nucleus through the
magnetic dipolar interaction. Finally, we also discuss how, in each of
these arrangements, switching the sensing state could allow for weak
coupling during VUV interrogation and stronger coupling during readout
[Fig.~\ref{fig:architectures}(d)].

\subsection{Direct \texorpdfstring{Th$^{3+}$}{Th3+} center}

The first arrangement is an unpaired electron localized mainly on Th,
which provides a direct hyperfine interaction.  One candidate is a
crystal-field doublet derived from a $5f^1$ configuration (possibly with
$5f$--$6d$ mixing).  That Th electronic states can carry resolvable
nuclear-state information is known from ionic spectroscopy
\cite{Thielking2018,Yamaguchi2024,Zitzer2025}, and anisotropic EPR has
been observed for Th-centered electronic states in molecular Th(III)
complexes \cite{Huh2019}.  From these cases, a coupling of tens to
hundreds of megahertz appears as a reasonable scale to investigate (the
actual values and the anisotropy being set by the crystal-field
wavefunctions).

Whether such a center can be read out by EPR or by ODMR depends on its
electronic transitions.  For EPR, the spin resonance has to be narrow
and stable enough.  For ODMR, an optical cycle (excitation and
relaxation) with spin-dependent emission is needed in addition.  Optical
access to the coupled electron--nuclear states of an $f$-electron ion
has been shown for single $^{171}\mathrm{Yb}^{3+}$ ions in
$\mathrm{YVO}_{4}$, where a nanophotonic cavity was used to initialize,
coherently control, and read out (in a single shot) the hyperfine states
\cite{Kindem2020}.  In the case of Th, whether an optical cycle can preserve the isomer depends on the electronic levels and on the nuclear-decay
channels.  For both EPR and ODMR, the charge state has to remain stable
during VUV interrogation and probing, and the electronic levels have to
be compatible with the survival of the isomer.

\subsection{Th-bound or hybridized defect electron}

The sensing electron can also be bound to a defect next to
substitutional Th (a vacancy, an interstitial complex, or a neighboring
ion of the charge-compensation environment).  With appreciable orbital
weight on Th, its hyperfine interaction could exceed the dipolar
coupling of a distant electron.  In addition, the surrounding defect
could provide the optical transitions.

The distribution of the electron between Th and the surrounding defect
is, in principle, accessible to hyperfine spectroscopy (cf. the
nitrogen-vacancy center in diamond, for which the interactions with
nitrogen and neighboring $^{13}\mathrm{C}$ nuclei constrain the spin
density around the vacancy \cite{Felton2009}).  For a Th-associated
complex, the same type of measurement would help determine the
electronic weight at Th, and whether the coupling exceeds the dipolar
contribution.

Several Th-associated defect configurations may contribute to the
measured spectrum. If their resonances overlap, the spectral change
caused by nuclear excitation can be harder to detect and to assign
to a particular configuration. Growth and annealing
conditions can be adjusted to favor particular defect geometries.
Control of impurity concentrations
and implantation and annealing conditions has, for example, enabled
stabilization of the neutral silicon-vacancy center in diamond
\cite{Rose2018}.  The contribution of a given geometry can also be
isolated by choosing a polarization that preferentially addresses its
transitions or by probing regions of the sample where that geometry is
more abundant.

In addition to the structural and charge-state assignment, it has to be
established whether the low-lying electronic states of a Th-associated
defect enable internal conversion or electronic-bridge processes
\cite{Beeks2021,Peik2021}.  Internal conversion and bridge-assisted decay can shorten the isomer lifetime and
reduce the population available for readout.

\subsection{Separate nearby spin defect}

A spin defect near Th could also sense the nuclear magnetic moment,
through the magnetic interaction between the two spins.  In this
arrangement the sensing electron is localized mainly on the defect, with
little of its density on Th, and the Th ion could keep its usual
tetravalent charge state.  Examples of how such a sensing spin could be
read out are nitrogen-vacancy centers in diamond \cite{Gruber1997} and
divacancies and silicon vacancies in SiC \cite{Christle2015,Widmann2015}.
In these defects, the photoluminescence intensity depends on the spin state, allowing the spin resonance to be read out optically. Microwave pulses can be used to manipulate the spin coherently \cite{Awschalom2018,Wolfowicz2021}.  With a defect of this type coupled to Th, one would look
(with the same combination of microwave control and optical readout) for
a change in its spin resonance upon excitation of the nucleus to the
isomer.

If the orbital overlap is negligible, what couples the two spins is
primarily the magnetic dipolar interaction: a few kilohertz at 1 nm,
decreasing as $r^{-3}$ and strongly orientation dependent (Supplemental
Sec.~\ref{sec:s_remote}).  Randomly placed defects thus have a broad
distribution of couplings, which is why placement is particularly
important here.  In a broadened ensemble CW spectrum, such weak
couplings are difficult to resolve, but not necessarily in an individual
pair, which (if sufficiently coherent) can be examined by pulsed
sensing.

This was shown with nitrogen-vacancy centers in diamond, for which
multipulse measurements detected individual $^{13}\mathrm{C}$ spins even
though their hyperfine coupling is weaker than the electron-spin
dephasing rate \cite{Kolkowitz2012,Taminiau2012}.  Electron--nuclear
double resonance and spin-echo methods \cite{SchweigerJeschke2001} are
other ways of revealing interactions that are difficult to separate in a
CW envelope.  Nevertheless, it remains important to place the sensing
defect close to Th (the closer, the larger the dipolar coupling), with
the usable separation depending on the orientation, linewidth, and
readout protocol.

\subsection{Switchable or gated sensing defect}

Since the hyperfine interaction that provides the readout also acts on
the nucleus while the laser interrogates it, the electronic
configuration could, in any of the sensing geometries discussed above,
be switched between nuclear interrogation and
readout. While the laser addresses the nuclear transition, the defect
could be kept in a spinless or weakly coupled state in order to reduce magnetic
shifts of the nuclear resonance and its sensitivity to fluctuations of
the sensing spin.  It would be switched to a paramagnetic state only
after the nuclear population has been prepared, the hyperfine coupling
of that state being large enough for a measurable electronic response.
Such switching of the spin (on and off) could be done, for example, (i)
by reversibly changing the charge state of the defect (e.g. by
controlling electron capture and release) or (ii) by changing the
occupied electronic level at fixed charge (e.g. by optical shelving, or
by populating a triplet in a defect with a singlet ground state).

Regarding (i), optical conversion between charge states has been
measured for the nitrogen-vacancy center in diamond (negative and
neutral states \cite{Aslam2013}) and for divacancies and silicon
vacancies in SiC (bright and dark charge states \cite{Wolfowicz2017}),
i.e. the electronic configuration can indeed be controlled.  Note,
however, that a dark charge state is not necessarily spinless.  An even closer example of temporarily introducing an electron
spin is the ST1 defect in diamond: its metastable triplet state was
used to read out and control a coupled nuclear spin, which could also
be manipulated while the defect was in its spin-free
electronic ground state \cite{Lee2013}.

Note that switching the sensing state is different from pulsing the
probe. Pulsing the illumination limits exposure to the probe, but the hyperfine interaction remains present whenever the unpaired electron
occupies the sensing state (also between the optical probe pulses).
Switching the defect to a different electronic configuration, on the other hand,
can reduce the hyperfine coupling itself during nuclear interrogation. However, this
benefit depends on what activation and reset do to the nucleus. For repeated
readout, the isomer must survive both activation and reset of the
sensing defect. In addition, charge can be moved, the sample heated, or
other electronic levels briefly populated during these steps, all of
which can shift the nuclear resonance, i.e. the next precision
interrogation has to wait until these shifts have settled.

\begin{table*}[t]
\caption{Candidate sensing-defect configurations and the measurements needed to assess them.  Optical readout requires additional spin-dependent optical dynamics;
EPR can be used without an optical emission cycle.}
\label{tab:architectures}
\begin{ruledtabular}
\begin{tabular}{@{}>{\raggedright\arraybackslash}p{0.15\textwidth}>{\raggedright\arraybackslash}p{0.20\textwidth}>{\raggedright\arraybackslash}p{0.23\textwidth}>{\raggedright\arraybackslash}p{0.33\textwidth}@{}}
Configuration & Coupling & Possible detection & Main experimental questions \\
\hline
Direct Th$^{3+}$ & On-site magnetic HFI; potentially tens--hundreds of MHz &
EPR; ODMR if an appropriate optical cycle exists &
Charge stability, linewidth, electronic levels, and isomer survival \\
Th-bound or hybridized & Contact, orbital, anisotropic, and dipolar
contributions depending on the wavefunction & EPR or optical spin detection &
Configuration assignment, ensemble heterogeneity, and charge dynamics \\
Separate nearby center & Predominantly dipolar; a few kHz at 1 nm &
Pulsed or single-center sensing & Placement, spin coherence, signal size,
and residual backaction \\
Switchable defect & Coupling activated during readout & EPR or optical
detection in the activated state & Switching reproducibility, transient
shifts, and population preservation \\
Isolated Th$^{4+}$ & No local unpaired electron in this configuration &
Direct nuclear optical detection & Reference for effects introduced by a
coupled paramagnetic defect \\
\end{tabular}
\end{ruledtabular}
\end{table*}

\section{An application to a fluoride resonator clock}
\label{sec:operation}

So far we have considered how an individual defect responds when the nucleus coupled to it is excited. That response depends on the coupling to Th and on the electronic transitions available for readout, both of which vary among the configurations discussed above.  For the total signal of a device, what
also counts is the number of laser-excited nuclei that are coupled to
defects within reach of the electronic probe, i.e. the excitation and
readout regions have to be brought together.  Several device geometries
could do this, and here we consider one example: a fluoride resonator,
with the Th-doped region placed where the optical mode that drives the
nuclear transition overlaps with the volume sampled by the electronic
probe.

For the optical part, we follow the nanophotonic nuclear-clock design proposed by Kraemer \textit{et al.}
\cite{Kraemer2026Nanophotonic}: a fluoride whispering-gallery-mode (WGM) resonator that incorporates Th, with the optical field
circulating near the rim, where, due to resonant buildup, a higher intensity is available to drive the nuclear transition. Kraemer \textit{et al.} also describe future integration with optical circuits, a thin-film fluoride platform, and nuclear-fluorescence detection   \cite{Kraemer2026Nanophotonic}. Here, we build on that proposal and consider how a Th-coupled electronic spin could provide an alternative detection approach.

\subsection{Matching nuclear excitation and local readout}

\begin{figure*}[!t]
\includegraphics[width=\textwidth]{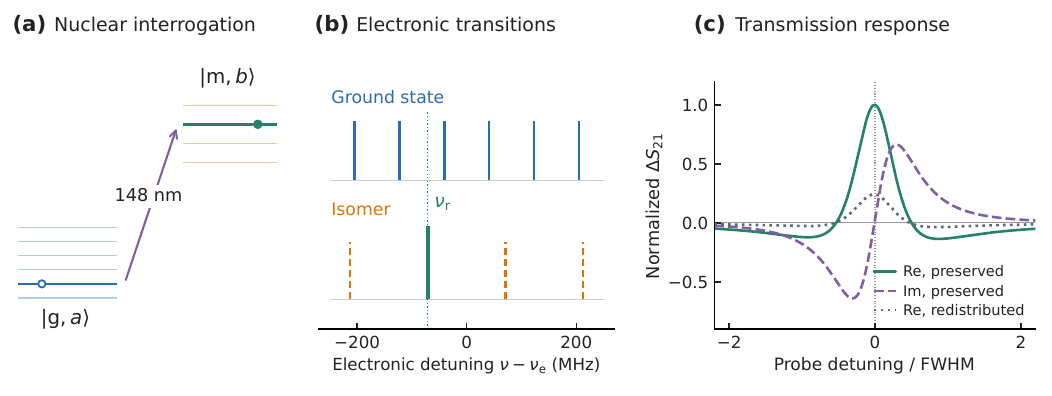}
\caption{Selective nuclear excitation and microwave readout for a fluoride
resonator platform \cite{Kraemer2026Nanophotonic}.
(a) A resolved 148-nm transition transfers population between particular
electron--nuclear states. The level positions are illustrative, and $a,b$
denote eigenstates rather than good $F$ quantum numbers.
(b) High-field EPR line positions for the nuclear ground state and isomer
at zero EFG. The highlighted inner line is the EPR transition
associated with the isomer sublevel populated by the selected nuclear
excitation. The other markers indicate where isomer lines would appear
if the remaining sublevels were populated. The microwave resonator is
tuned to the frequency of the highlighted line, marked $\nu_{\mathrm{r}}$.
(c) Calculated change in complex microwave transmission, $\Delta S_{21}$,
between resonant nuclear interrogation and a matched reference. The
real and imaginary parts are shown for the case in which the
laser-prepared sublevel distribution is preserved. Dotted curve:
real part after complete redistribution within each nuclear manifold, for
the same transferred fraction of $10^{-3}$. All curves are divided by the
peak magnitude of the preserved response, and the microwave probe detuning
is in units of the full width at half maximum (FWHM) of the bare resonator. Supplemental
Sec.~\ref{sec:s_microwave} and Fig.~\ref{fig:s_resonator} give the model and the absolute transmission
changes.}
\label{fig:device}
\end{figure*}

In such a device, the nuclear population would be prepared by the
optical resonator and measured by the sensing defects
[Fig.~\ref{fig:device}], for which the implanted Th distribution, the
optical mode, and the electronic detection volume must overlap.  Nuclei
outside that region contribute little to the useful signal, however
large the total implanted population.  Moreover, since defects coupled
to Th nuclei that the optical mode does not excite can still be detected
by the electronic probe, they contribute to the background against which
the change in nuclear population is measured, i.e. that change can be
made a larger fraction of the detected signal by restricting the readout
to the optically addressed region.  The way to achieve this spatial
matching is different for the two readout methods.
For optical readout (i.e. if the sensing defect is optically
addressable), the collection optics should gather the fluorescence of
the sensing defects coupled to the Th nuclei excited by the
interrogation laser, whereas for microwave readout (which only requires
a paramagnetic sensing defect, not necessarily an optically active one)
those defects should lie where the oscillating magnetic field of the
circuit couples strongly enough to their spin transitions for a change
in nuclear population to be detected in the microwave response.

The laser is tuned to a resolved nuclear line, which fixes the
ground-state sublevels that lose population in this overlap volume and
the isomer sublevels that gain it.  Provided that this distribution is
preserved during readout, the changes in the electronic spectrum are concentrated in the transitions associated with those sublevels. The choice of nuclear line therefore tells us where in the electronic
spectrum to look for a decrease of the ground-state signal and an
increase of the isomer signal [Fig.~\ref{fig:resolvability}(d,e)].  The
branch, polarization, and delay then have to be chosen such that nuclear
frequency stability is combined with sufficient excitation strength and
retention of a useful electronic response.  The population to be
measured can be prepared either by direct excitation near 148 nm or by
resonator-assisted two-photon excitation near 296 nm
\cite{Kraemer2026Nanophotonic}.  For one-photon M1 excitation, we use the
transition weights given in Supplemental Sec.~\ref{sec:s_selected},
whereas for two-photon excitation the prepared distribution follows from
the corresponding effective two-photon operator and its polarization
dependence.

For direct excitation near 148~nm, Huang \textit{et al.} delivered
approximately $5~\mu$W of continuous-wave power to a
1-mm-diameter spot on \CaF{} and estimated a steady-state
isomer fraction of about $0.5\%$ near the entrance surface
\cite{Huang2026}.  Note that this is a steady-state value, of which a
short interrogation reaches only a small part (for the same excitation
rate and lifetime, and starting from the ground state, the fraction
after 10~s is of the order of $10^{-4}$).  How large a fraction is
prepared in the sensing-defect class depends on the local irradiance, the strength and width of the selected nuclear line, and the
interrogation time (see Supplemental
Sec.~\ref{sec:s_isomer_preparation} for reference estimates for the
branch used in Fig.~\ref{fig:device}).

If the sensing state and readout cycle preserve the isomer, the prepared
population can be measured electronically while the nuclei remain in
the isomer, i.e. without having to wait for the detection of a nuclear
decay photon (as is the case for nuclear-fluorescence detection).  The optical structure
could then be designed around the interrogation field, its losses, and its
influence on nuclear decay, while defect-fluorescence extraction or
microwave coupling would be developed separately for the readout.

\subsection{Optical and microwave detection options}

For a defect with a spin-dependent optical cycle, the spin resonance
can be detected by driving the electronic spin transitions with
microwaves and monitoring the resulting change in photoluminescence.
This is known as photoluminescence-detected magnetic resonance (PLDMR),
and can be applied to an ensemble even when the emitting defect has yet
to be identified. The fluorescence from the active rim
could be collected directly or routed to a detector through a separate
optical mode or waveguide, using collection schemes developed for
solid-state spin systems \cite{Gruber1997,Kindem2020,Wan2018}, with the
collection optics chosen according to the emission wavelength of the
defect and the device geometry.  The optical excitation conditions must
then provide sufficient spin contrast while preserving the isomer.

Alternatively, the spin resonance can be detected directly by EPR, with
the microwave response of the circuit itself providing the readout
signal. This makes the method less restrictive than optical detection,
since it is also applicable to optically dark defects. A thin fluoride film or an implanted surface layer can be placed near a current antinode of a
coplanar waveguide or next to an exposed inductive loop, where the
oscillating magnetic field couples to the sensing spins
\cite{Malissa2013,Abhyankar2020,Cho2023}, so that a change in spin
susceptibility following nuclear excitation would appear as a change in
the amplitude or phase of the microwave transmission.  If the inductive
geometry is an open one, the fluoride surface can remain optically
accessible.  There is, however, a compromise to be made in the position
of the conductor: close enough to the sensing layer to couple to it, but
with only a small overlap with the circulating optical field (to limit
optical absorption).

Regarding the operating conditions of direct EPR (temperature, static
magnetic field, and microwave drive), they are dictated by the
polarization, linewidth, and relaxation of the defect.  Whether a
normal-metal or a superconducting resonator is used then depends on the
microwave losses under those conditions and on the optical exposure.
Copper microresonators have
enabled sensitive spin detection at 10~K \cite{Artzi2015}, and gold
microresonators have been used for CW EPR at room temperature
\cite{Abhyankar2020}, whereas superconducting resonators can improve the
inductive sensitivity owing to their lower microwave loss
\cite{Bienfait2016,Ranjan2020}.  In the fluoride device, what determines
whether this advantage is preserved is the quality factor in the applied
field, and how quickly it recovers after illumination.

Next, we use a superconducting resonator to illustrate how direct EPR could
detect nuclear excitation in the fluoride device.

\subsection{A superconducting-resonator implementation}

For the fluoride optical resonator proposed by Kraemer \textit{et al.}
\cite{Kraemer2026Nanophotonic}, this microwave measurement would be
implemented with an implanted fluoride layer close to a narrow inductive
section of an Nb resonator.
Since the magnetic field is concentrated near the conductor, the
electronic spins close to it contribute most strongly to the response
measured through the feedline. Nb circuits have already resolved the
hyperfine structure of diamond P1 centers and enabled EPR measurements of
silicon donors \cite{Schuster2010,Malissa2013}.

Figure~\ref{fig:resolvability}(d,e) shows how selective nuclear
excitation changes the full EPR spectrum.  For the resonator example we
choose a different nuclear branch, since the readout probes only a
narrow frequency window: in the zero-EFG spectrum, the inner isomer
lines lie between ground-state lines, whereas the outer isomer lines
nearly coincide with the outermost ground-state lines.  We therefore
excite the branch that connects the ground-state sublevel $m_I=3/2$ to
the isomer sublevel $m_I=1/2$ (associated with an inner EPR line) and
tune the microwave resonator to that line [Fig.~\ref{fig:device}(a,b)].
The model in Supplemental Sec.~\ref{sec:s_microwave} includes this
growth as well as the compensating ground-state depletion, under the
assumption that the electrons equilibrate thermally within each nuclear
sublevel while nuclear redistribution remains slow, i.e. it describes
readout after electronic relaxation, with the selected nuclear
distribution still preserved.

When population is transferred from the nuclear ground state to the
isomer, the strengths of the corresponding EPR lines change, and with
them the microwave susceptibility of the sensing spins.  The absorptive part of the susceptibility determines how much microwave energy the resonator loses to the spins. Increased absorption broadens the resonance, while reduced absorption narrows it. The dispersive part changes the effective inductance of the circuit and thereby shifts the resonance frequency.  Both the width and the frequency can be measured
via the complex transmission coefficient $S_{21}$, from which the
nuclear population is then inferred.  For
a differential measurement we define
\begin{equation}
\Delta S_{21}=S_{21}^{\mathrm{res}}-S_{21}^{\mathrm{ref}},
\label{eq:transmission_difference}
\end{equation}
where $S_{21}^{\mathrm{res}}$ is measured after resonant nuclear
interrogation and $S_{21}^{\mathrm{ref}}$ in a matched reference cycle.
The reference cycle differs from the resonant one only in the laser
frequency, which is detuned from the nuclear resonance (same optical
exposure, timing, magnetic field, and microwave readout settings).
Matching these settings helps distinguish the response to nuclear population transfer from light-induced heating, charge changes, and resonator recovery after illumination.  A
full EPR spectrum does not have to be acquired in every cycle.  Instead,
a small population change can be detected by probing at a fixed
microwave frequency, in a suitable transmission quadrature
[Fig.~\ref{fig:device}(c)], with field or frequency scans from time to
time to verify the line assignment and its stability.  The probe
frequency and the quadrature can be chosen based on the measured
response and noise, which includes amplifier noise, resonator
fluctuations, and the ground-state spin background.

The transmission in Fig.~\ref{fig:device}(c) is calculated for a
6-GHz microwave resonator with a bare loaded quality factor of
$5\times10^4$, assuming thermal electronic spin populations at 2~K
within each nuclear sublevel.
The active fraction is taken as unity, i.e. we assume that every
implanted Th nucleus in the modeled layer belongs to the sensing
configuration and orientation class addressed by the measurement.  The
coupling to the resonator is not the same for all sensing defects, since
the microwave magnetic field varies across the implanted layer (defects
close to the inductive element couple more strongly, and contribute more
to the transmission signal, than those farther away).  The total signal
is therefore a sum over the layer, with each contribution weighted by the squared magnitude of the local coupling.  In this
geometry, the result is equivalent to the signal from a much smaller
ensemble of nuclei coupled to defects in the region of strong microwave
coupling.  If the prepared sublevel distribution is preserved, all of the transferred
population contributes to the selected isomer line, whereas after
complete redistribution only one quarter of it occupies the sublevel
associated with that line, i.e. the calculated response for the same
transferred fraction is correspondingly smaller
[Fig.~\ref{fig:device}(c)].
The model inputs and the absolute transmission change are given in
Supplemental Sec.~\ref{sec:s_microwave}, where we also estimate the
loss of signal when only a small fraction of the implanted Th belongs to
the addressed defect class, and how much of it can be recovered by
cooling the electronic spins and by transferring more nuclear
population. %

In a fabricated device, obtaining the overlap between nuclear
excitation and electronic readout requires bringing the microwave
field close to the optically addressed nuclei, although the two mode
profiles need not be identical. Having a separate microwave chip is compatible
with implanting and annealing the fluoride resonator
before assembly, with the interface spacing and conductor absorption
being included in the overlap calculation.  A complementary planar
approach would be to grow an epitaxial \CaF{} layer on Si(111) before
depositing and
patterning Nb, and to implant into an exposed fluoride area near the inductive
element. Radiative decay of \Thm{} has been observed in epitaxial
\CaF{}/Si films, where the isomer was populated by the decay of
implanted radioactive precursors \cite{Kraemer2023, Pineda2025}.
This shows that the type of thin fluoride layer proposed here can
host an isomer population that is detectable through its radiative
decay.

\section{Outlook: first steps toward hyperfine-mediated electronic readout}
\label{sec:discovery}

The first thing needed is a paramagnetic defect that can be associated
with Th and that can be probed reproducibly.  An accessible EPR
resonance provides a starting point for identifying such a center and,
if the readout is to be optical,
an optical signal assigned to the center must in addition change when
that same spin resonance is driven.  The charge state and electronic spectrum of the defect should then be checked under the intended
preparation and readout conditions (if either of them changed, the
signal could differ from one measurement cycle to the next).

The next step is to establish how the electronic spectrum changes when
the Th nucleus occupies the isomer.  This can be tested directly by resonant excitation if the relevant nuclear branch is known
and the laser produces a sufficient isomer population.  Otherwise
(branch not yet located, or too few isomers prepared by the laser for
an initial assignment), one can first search for the electronic
signature in an isomer-rich sample that has been prepared independently.
Isomer populations have indeed been
prepared independently of laser excitation in several ways: ionic
hyperfine spectroscopy was performed on percent-level isomer
populations produced by recoil \cite{Thielking2018} and, in wide-gap solids, radiative isomer decay has
been observed following precursor implantation
\cite{Kraemer2023,Pineda2025} and following resonant X-ray excitation
\cite{Hiraki2024}. For the representative 10-min ISOLDE implantation
considered in Supplemental Sec.~\ref{sec:s_isomer_preparation},
about $5\%$ of the thorium nuclei already formed are in the isomer
near the time of maximum isomer population.

In addition to providing such an isomer-rich sample, radioactive feeding
allows the initial electronic spectra to be recorded with the 148-nm
interrogation beam off, which simplifies assigning a change in the
spectrum to the nuclear population, since the interrogation light could
itself alter the charge state of the defect or generate background
luminescence.  Moreover, the light can act on the nuclear population
itself, as shown by the quenching observed under off-resonant VUV
irradiation in Th-doped \CaF{} \cite{Schaden2025}.

With a parent-fed sample, one could record a series of electronic
spectra and compare their evolution with the calculated ground-state
and isomer populations. These populations evolve differently, since the
precursors continue to produce isomers
after implantation, i.e. the absolute isomer population can initially
rise even as its fraction of the thorium population falls. A candidate
for the isomer signature would then be a spectral feature with the time
dependence of the calculated isomer population.

Once the relevant nuclear branch is known, the next test is to scan
the 148-nm laser across the resonance and check whether controlled
nuclear excitation produces the expected electronic response. Finally,
once the electronic
response to resonant excitation has been established, an independent
measurement of the change in isomer population would allow us to
calibrate the electronic response per transferred nucleus. Together
with the measured readout noise, this calibration gives the smallest
change in isomer population that can still be detected in a given
readout time. This would then allow for a comparison between electronic
readout and nuclear fluorescence or absorption, under comparable sample
and excitation conditions.

\section{Conclusion}

We have examined how hyperfine coupling can be used to measure the \Th{} isomer population through the spin resonance of an
associated defect. In our calculations,
preserving the sublevel distribution prepared by selective nuclear
excitation gives a larger electronic response per transferred nucleus
than complete redistribution, even when the electronic hyperfine lines
overlap.

Starting with an isomer-rich sample (e.g. fed by the decay
of a parent isotope) would make it easier to identify defects whose electronic
resonances differ between the nuclear ground state and the isomer. With
such a signature identified, one would then prepare the isomer by
resonant laser excitation and test whether the electronic signal follows
the laser-created population.

For compact solid-state clocks, a local electronic readout has two
potential advantages.  First, since the population would be measured
through sensing defects in the same small volume, the optical structure
could be designed primarily for efficient nuclear excitation.  Second,
nuclear excitation and decay could be linked to specific defect
configurations in a crystal, which would help establish how the nuclear
transition depends on the local environment, i.e. which sites are
easiest to excite and which best preserve the isomer, and thus guide the
choice of materials for future clocks.

Research on paramagnetic and optically active defects has a long
history, whereas laser spectroscopy of the \Th{} nuclear transition
in solids was demonstrated only recently, more than two
decades after the \Th{} nuclear clock was proposed.
What we propose in this Perspective, i.e. to use a nearby defect to tell
whether a laser has excited the nucleus, connects the two fields:
nuclear-clock research would gain the methods of solid-state spin
sensing, and defect spectroscopy a new way to study the hyperfine
interaction (changing the nuclear spin and moments at a given site, and
following how the electronic spectrum changes as a result).  On the
device side, photonic and microwave developments share the same design
problem, which is to bring optical excitation and spin readout to the
same small ensemble of nuclei.  With both functions integrated on a
chip, a compact solid-state nuclear clock could be envisaged in which
the laser is locked to the nuclear transition using the hyperfine
readout signal as feedback.

\begin{acknowledgments}
This work was funded by KU Leuven and FWO Vlaanderen.
It also received support through the QuantERA project ResonaTHOR,
with funding from FWO Vlaanderen (G0BHF26N) and co-funding from
the European Commission.
\end{acknowledgments}

\clearpage
\onecolumngrid
\setcounter{section}{0}
\setcounter{subsection}{0}
\setcounter{equation}{0}
\setcounter{figure}{0}
\setcounter{table}{0}
\renewcommand{\theHfigure}{S.\arabic{figure}}
\renewcommand{\theHtable}{S.\arabic{table}}
\renewcommand{\theHequation}{S.\arabic{equation}}
\pdfbookmark[0]{Supplemental Material}{supplement}
\begin{center}
{\large\bfseries Supplemental Material for \\ Hyperfine-mediated electronic readout of
the \texorpdfstring{\Th}{229Th} isomer in a solid-state nuclear clock\par}
\vspace{0.6em}
Lino M. C. Pereira\textsuperscript{1,*}\\[0.3em]
{\small\itshape\textsuperscript{1}Quantum Solid-State Physics, KU Leuven,
Celestijnenlaan 200D, 3001 Leuven, Belgium\par}
{\small\textsuperscript{*}\href{mailto:lino.pereira@kuleuven.be}{lino.pereira@kuleuven.be}\par}
\end{center}
\vspace{0.6em}
\twocolumngrid

\raggedbottom
\clubpenalty=10000
\widowpenalty=10000
\brokenpenalty=10000
\renewcommand{\thesection}{S\arabic{section}}
\renewcommand{\thesubsection}{\thesection.\arabic{subsection}}
\makeatletter
\renewcommand{\p@subsection}{}
\makeatother
\renewcommand{\thefigure}{S\arabic{figure}}
\renewcommand{\thetable}{S\arabic{table}}
\renewcommand{\theequation}{S\arabic{equation}}

\section{Spin Hamiltonian and reference line shapes}
\label{sec:s_hamiltonian}

In order to isolate the effect of the nuclear spin and magnetic moment on the
electronic spectrum, we start with an effective $S=1/2$, isotropic
$g$ and $A_n$, and zero electric-field gradient (EFG).  We use the
effective Hamiltonian of main text Eq.~(\ref{eq:hamiltonian}), with
dimensionless spin operators and with the magnetic hyperfine and
quadrupole tensors in frequency units
\cite{SM-SchweigerJeschke2001,SM-StollSchweiger2006}.  To leading order in the
electronic high-field limit, the energies are
\begin{equation}
E_n(m_S,m_I)/h\simeq
\nu_{\mathrm e}m_S-g_n\mu_{\mathrm N}Bm_I/h+A_nm_Sm_I,
\label{eq:s_energies}
\end{equation}
where $\nu_{\mathrm e}=g\mu_{\mathrm B}B/h$ and
$n\in\{\mathrm g,\mathrm m\}$ labels the nuclear ground state or
isomer.  For an electronic transition that preserves $m_I$, the nuclear
Zeeman energy is the same in both levels and drops out of the energy difference between the $m_S=+1/2$ and $m_S=-1/2$ levels, which gives
\begin{equation}
\nu_n(m_I)\simeq\nu_{\mathrm e}+A_nm_I,
\qquad m_I=-I_n,\ldots,I_n.
\label{eq:s_positions}
\end{equation}
There is one component per value of $m_I$: six lines for the
ground-state multiplet ($I_{\mathrm g}=5/2$) and four for the isomer
multiplet ($I_{\mathrm m}=3/2$).

The spacing between adjacent lines is $|A_n|$.  If the electronic
wavefunction is the same for both nuclear states, $A_n\propto\mu_n/I_n$,
and from the measured nuclear moments one obtains
$A_{\mathrm m}/A_{\mathrm g}=-1.73\pm0.25$ \cite{SM-Thielking2018}.
The relative line spacing is given by the magnitude of this ratio.  Its
negative sign means that the order of the $m_I$ components is reversed
in one multiplet relative to the other, but reversing this order leaves the symmetric line shape of each equally weighted multiplet unchanged.  For
the frequency scale, we take $|A_{\mathrm g}|=82$ MHz from the free-ion
$5F_{5/2}$ hyperfine constant \cite{SM-Zitzer2025}.  For a specific
crystal-field doublet, the effective parameters would be obtained by
projecting the electronic magnetic moment and hyperfine operators onto
that doublet.

The components are broadened with a Gaussian of full width at half
maximum (FWHM) $\Gamma$.  With the normalized detuning
$x=(\nu-\nu_{\mathrm e})/|A_{\mathrm g}|$ and width
$\gamma=\Gamma/|A_{\mathrm g}|$, the unit-area profile is
\begin{equation}
G(x;\gamma)=\frac{2\sqrt{\ln2}}{\gamma\sqrt{\pi}}
\exp\!\left(-\frac{4\ln2\,x^2}{\gamma^2}\right).
\label{eq:s_gaussian}
\end{equation}
The reference spectrum is the sum of these profiles, centered at the
positions of Eq.~(\ref{eq:s_positions}) and with equal weights (equal
nuclear sublevel populations and equal electronic transition
strengths):
\begin{equation}
s_n(x;\gamma)=\frac{1}{2I_n+1}
\sum_{m_I=-I_n}^{I_n}
G\!\left(x-\frac{A_n}{|A_{\mathrm g}|}m_I;\gamma\right),
\label{eq:s_template}
\end{equation}
with $\int s_n(x;\gamma)\,dx=1$ for either nuclear state.
In main Fig.~\ref{fig:resolvability}(a), the spectra are shown for
$-4.2\leq x\leq4.2$ and each ground-state and isomer pair has a common
display scale.  The overlap integrals, however, are evaluated over the
full detuning axis.

The overlap of the two multiplets also depends on the tails of the
individual lines.  In Fig.~\ref{fig:s_robustness}, we therefore compare,
at fixed FWHM, the Gaussian with the unit-area Lorentzian
\begin{equation}
L(x;\gamma)=\frac{\gamma/(2\pi)}{x^2+(\gamma/2)^2}
\label{eq:s_lorentzian}
\end{equation}
and with the equal-weight pseudo-Voigt mixture $(G+L)/2$, the width
describing in all three cases the broadened ensemble spectrum.  For all
three profiles, the two multiplets become harder to distinguish as the
lines broaden [Fig.~\ref{fig:s_robustness}(a)], with the longer
Lorentzian tails giving the largest overlap at a given FWHM.

\section{Spectral distinction and line-shape robustness}
\label{sec:s_overlap}

We now quantify, with the reference spectra of
Sec.~\ref{sec:s_hamiltonian}, how well the isomer signal can be
separated from the ground-state background.  The model for the measured
spectrum is a sum of the two reference spectra, each with a fitted
amplitude.  If both amplitudes are free, the fitted ground-state
amplitude can absorb the part of the isomer spectrum that is
proportional to the ground-state spectrum.  This overlap is quantified
with the inner product $\langle a,b\rangle=\int a(x)b(x)\,dx$, by
defining
\begin{equation}
\rho=\frac{\langle s_{\mathrm g},s_{\mathrm m}\rangle}
{\|s_{\mathrm g}\|_2\|s_{\mathrm m}\|_2},
\qquad q=\sqrt{1-\rho^2}.
\label{eq:s_q}
\end{equation}
Subtracting the projection onto $s_{\mathrm g}$ leaves the part of
the isomer spectrum that distinguishes the two amplitudes,
\begin{equation}
\begin{split}
s_{\mathrm m}^{\perp}
&=s_{\mathrm m}
-\frac{\langle s_{\mathrm g},s_{\mathrm m}\rangle}
{\|s_{\mathrm g}\|_2^2}s_{\mathrm g},\\
\|s_{\mathrm m}^{\perp}\|_2&=q\|s_{\mathrm m}\|_2.
\end{split}
\label{eq:s_projection}
\end{equation}
The fraction of the isomer spectral norm that is available to
distinguish the two amplitudes is thus given by $q$.  For equally spaced
samples with independent noise of equal variance, the information on
the isomer amplitude is proportional to
$\|s_{\mathrm m}^{\perp}\|_2^2$, so that at a given linewidth fitting
the ground-state amplitude leaves a fraction $q^2$ of the information
that would be available if that amplitude were known.  Since broadening
changes both $q$ and the norm $\|s_{\mathrm m}\|_2$, both quantities
enter the estimate of population sensitivity.

\begin{figure*}[t]
\includegraphics[width=\textwidth]{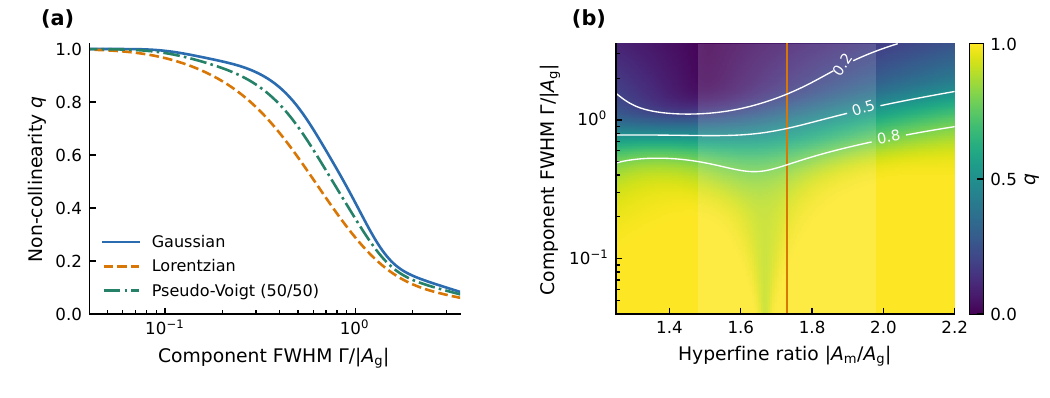}
\caption{Spectral distinction for the redistributed reference
populations. (a) Non-collinearity $q$ of Eq.~(\ref{eq:s_q}) as a function
of the component
FWHM for Gaussian, Lorentzian, and equal-weight pseudo-Voigt profiles,
with $A_{\mathrm m}/A_{\mathrm g}=-1.73$.
(b) Gaussian $q$ as a function of component width and
$|A_{\mathrm m}/A_{\mathrm g}|$. The vertical line marks the central
value of 1.73, and the shaded band indicates its $\pm0.25$
uncertainty. The components have equal weights throughout.}
\label{fig:s_robustness}
\end{figure*}

For Gaussian components, $q$ falls from about $0.97$ at $\gamma=0.15$
to $0.70$ at $\gamma=0.60$ and $0.14$ at $\gamma=2.00$.
Although the two multiplets have different numbers of lines, their
outermost lines span comparable frequency ranges
($5|A_{\mathrm g}|$ and $3|A_{\mathrm m}|\simeq5.19|A_{\mathrm g}|$),
and the variances of the line centers are also similar ($35/12$ and
$(5/4)(1.73)^2$ in units of $|A_{\mathrm g}|^2$).  The two multiplets
differ mainly in the internal arrangement of their lines, which is hard
to distinguish once the individual lines have broadened and merged.
This is why the envelopes become more alike, for all three profiles
[Fig.~\ref{fig:s_robustness}(a)].

The isomer line centers shift when the hyperfine ratio is changed, and
the broadened envelopes can become more alike or less alike.  At
$\gamma=2$, the Gaussian $q$ values are approximately $0.025$, $0.14$,
and $0.29$ for $|A_{\mathrm m}/A_{\mathrm g}|=1.48$, $1.73$, and $1.98$,
respectively [Fig.~\ref{fig:s_robustness}(b)].  Of these three ratios, $1.48$ gives the closest variances of the two sets of line centers and the smallest $q$.  At which linewidth the two spectra
become difficult to distinguish is thus a matter of both the hyperfine
ratio and the assumed line shape.

For the unit-area reference spectra, transferring a fraction $f$ from
the ground state to the isomer gives
$\Delta s=f(s_{\mathrm m}-s_{\mathrm g})$.  The two spectra have the same
area, and the change is one of spectral shape only (zero integrated
difference).  This is not necessarily the case for an experimental
spectrum, in which the total area is the sum of the electronic
transition strengths weighted by the occupations of the sublevels
involved, i.e. the integrated response per nucleus can be different for
the ground state and for the isomer.  We include these weights in
Sec.~\ref{sec:s_selected}, where we also consider how background
variations affect the inferred population change.

\section{Dipolar coupling to a separate electron}
\label{sec:s_remote}

At a given linewidth $\Gamma$, the ratio $\Gamma/|A_{\mathrm g}|$
depends on how strongly the sensing electron couples to the nucleus.
For an electron localized on a nearby defect, at a different site from
Th, the question is thus whether its coupling to the Th nucleus is
strong enough to give a measurable difference between the ground-state
and isomer spectra in a CW measurement, which we evaluate by estimating
the coupling from the magnetic dipole interaction alone (as a function
of the electron--nucleus separation) and comparing it with the
electronic linewidth.  At a separation $r$, the interaction between the
electronic moment $\bm\mu_{\mathrm e}$ and the nuclear moment
$\bm\mu_n$ is
\begin{equation}
H_{\mathrm{dd}}=\frac{\mu_0}{4\pi r^3}
\left[\bm\mu_{\mathrm e}\cdot\bm\mu_n
-3(\bm\mu_{\mathrm e}\cdot\hat{\bm r})
(\bm\mu_n\cdot\hat{\bm r})\right],
\label{eq:s_dipolar}
\end{equation}
where $\hat{\bm r}$ is the unit vector along the electron--nucleus
separation. In the secular approximation, the coupling strength in
frequency units is the magnitude of
\begin{equation}
\frac{\mu_0g_{\mathrm e}\mu_{\mathrm B}g_n\mu_{\mathrm N}}
{4\pi h r^3}(1-3\cos^2\theta),
\label{eq:s_dipolar_scale}
\end{equation}
where $\theta$ is the angle between $\hat{\bm r}$ and the static
magnetic field.  For the nuclear ground state, $g_{\mathrm e}=2$
and $g_{n,\mathrm g}=0.360/(5/2)=0.144$ give a prefactor of
$2.04~\mathrm{kHz}(1~\mathrm{nm}/r)^3$, which rises to about
$16.3~\mathrm{kHz}$ at $0.5~\mathrm{nm}$ and $75~\mathrm{kHz}$
at $0.3~\mathrm{nm}$.  The orientation matters even at these short
distances, since the secular angular factor vanishes at the magic angle.

In an ensemble, the couplings are thus spread over a range of values,
due to variations in both distance and orientation.  In addition, the
prefactors quoted above are in the kilohertz range, i.e. well below the
megahertz-scale electronic component widths (12.3--164~MHz) used in the
examples of this work.  When the resulting splittings are small compared
to the CW linewidth, a stronger coupling (from contact interaction or
hybridization) can help resolve the response of the two nuclear states,
whereas for an individual weakly coupled pair a pulse sequence can probe
the effect of the dipolar interaction on the spin evolution, provided
that the electron remains coherent long enough, as demonstrated for
$^{13}$C nuclei coupled to nitrogen-vacancy centers
\cite{SM-Kolkowitz2012,SM-Taminiau2012}.

\section{Electric-field gradients and electronic transitions}
\label{sec:s_efg}

In the zero-EFG reference spectra, each nuclear projection gives one
microwave line, but a quadrupole interaction can mix these projections
and thereby change the frequencies and strengths of the microwave
transitions.  To evaluate this effect, we write the quadrupole
Hamiltonian in the principal-axis frame of the EFG, with the components
ordered as $|V_{zz}|\geq|V_{yy}|\geq|V_{xx}|$ and
$\eta_Q=(V_{xx}-V_{yy})/V_{zz}$, and obtain, in this frame,
\begin{equation}
\begin{split}
\frac{H_{Q,n}}{h}={}&\frac{C_{Q,n}}{4I_n(2I_n-1)}
\big[3I_{n,z}^2-I_n(I_n+1)\\
&\quad+\eta_Q(I_{n,x}^2-I_{n,y}^2)\big],
\end{split}
\label{eq:s_quadrupole}
\end{equation}
where $C_{Q,n}=Q_nV_{zz}/h$ and the scalar nuclear quadrupole moment
$Q_n$ includes the charge. Using
$I_{n,x}^2+I_{n,y}^2+I_{n,z}^2=I_n(I_n+1)$, we obtain the tensor
used in main text Eq.~(\ref{eq:hamiltonian}),
\begin{equation}
\bm Q_n=
\frac{C_{Q,n}}{4I_n(2I_n-1)}
\operatorname{diag}(\eta_Q-1,-\eta_Q-1,2).
\label{eq:s_Qtensor}
\end{equation}
The conversion
$1~e\,\mathrm{b\,V\,\mathring A^{-2}}/h = 2.418$ MHz gives
$C_{Q,n}$ and the coefficients in Eqs.~(\ref{eq:s_quadrupole}) and
(\ref{eq:s_Qtensor}) in ordinary frequency units.

For the D center in \CaF{}, the measured parameters are
$Q_{\mathrm g}V_{zz}=335.32(2)~e\,\mathrm{b\,V\,\mathring A^{-2}}$,
$\eta_Q=0.57183(9)$, and $Q_{\mathrm m}/Q_{\mathrm g}=0.57005(2)$
\cite{SM-Morawetz2026}, which give $C_{Q,\mathrm g}=810.8$ MHz and $C_{Q,\mathrm m}=462.2$ MHz.
For the nuclear quadrupole Hamiltonian alone, the successive gaps
between the ground-state doublets are then 158.9 and 230.2 MHz (i.e. a
total span of 389.1 MHz), and the two isomer doublets are separated by
243.4 MHz.

\begin{table}[t]
\caption{EFG inputs for main text Fig.~\ref{fig:resolvability} and the
calculations for selective nuclear preparation. $V_{zz}$ is given in
$\mathrm{V\,\mathring A^{-2}}$. For the D center, the tabulated $V_{zz}$
is obtained from the measured product $Q_{\mathrm g}V_{zz}$ using
$Q_{\mathrm g}=3.11~e\,\mathrm b$. The calculation uses the unrounded
product. LiCAF and LiSAF denote LiCaAlF$_6$ and LiSrAlF$_6$,
respectively. The C labels refer to the compensation models of
Ref.~\cite{SM-Pimon2026LiCAF}.}
\label{tab:s_efg}
\begin{ruledtabular}
\begin{tabular}{lrr}
Configuration & $V_{zz}$ & $\eta_Q$\\
\hline
Zero-EFG reference & 0 & 0\\
\CaF{}, D center \cite{SM-Morawetz2026} & 108 & 0.57183\\
\CaF{}, F pair $180^\circ$ \cite{SM-Dessovic2014} & $-296.7$ & 0.00\\
\CaF{}, F pair $125.3^\circ$ \cite{SM-Dessovic2014} & $-265.5$ & 0.20\\
LiCAF, C11 & $-386.16$ & 0.06\\
LiCAF, C13 & 183.30 & 0.96\\
LiCAF, C17 & 433.00 & 0.92\\
LiSAF, C11 & $-522.28$ & 0.26\\
LiSAF, C19 & $-102.41$ & 0.81
\end{tabular}
\end{ruledtabular}
\end{table}

In addition to the D-center data, Table~\ref{tab:s_efg} lists calculated
EFGs for several Th environments. We convert these gradients to quadrupole coupling constants using $Q_{\mathrm g}=3.11~e\,\mathrm b$ and the same
ratio $Q_{\mathrm m}/Q_{\mathrm g}$.  Most of these environments describe
closed-shell Th$^{4+}$ \cite{SM-Dessovic2014,SM-Pimon2026LiCAF}, and we use the
same magnetic hyperfine parameters for each of them in order to compare
the effects of EFG strength, symmetry, and orientation on the microwave
spectrum.  Since introducing a sensing electron can change both the EFG
and the electronic parameters, a calculation for a specific paramagnetic
center would require its own values of both.

How the quadrupole interaction affects the microwave spectrum depends on
the direction of the magnetic field.  In the secular limit, an axial EFG aligned with the field gives both levels of a $\Delta m_I=0$ electronic transition the same quadrupole energy. This contribution cancels in the transition frequency.  An oblique field or an asymmetric EFG, on the other hand,
can mix different $m_I$ projections, and we then obtain the transition
frequencies and strengths from the eigenstates of the full Hamiltonian.

The calculation includes the electronic and nuclear Zeeman terms, the
isotropic magnetic hyperfine coupling, and the quadrupole interaction,
with $S=1/2$, $g=2$, $B=0.35$ T, $A_{\mathrm g}=82$ MHz, and
$A_{\mathrm m}/A_{\mathrm g}=-1.73$, and with nuclear Zeeman factors
$g_{n,\mathrm g}=0.144$ and $g_{n,\mathrm m}=-1.73g_{n,\mathrm g}$.  At
this field, the electronic Zeeman splitting is approximately 9.8 GHz and
the ground-state nuclear Zeeman coefficient is 0.384 MHz.  On the scale
of the hyperfine and quadrupole interactions, the two electronic branches
are thus well separated (even where the quadrupole interaction strongly
mixes the nuclear projections within each branch).

For the microwave transition strength, we average the squared matrix
element over two orthogonal linear polarizations transverse to $\bm B$.  For main Fig.~\ref{fig:resolvability}(b,c), the nuclear
sublevels of the lower electronic branch are populated equally and the
upper branch is left empty, and each ground-state and isomer spectrum is
normalized to unit area in order to compare their shapes.  With a
Gaussian component FWHM of 49.2 MHz, the D-center EFG gives $q=0.683$
for $\bm B\parallel z$ and $q = 0.417$ with the field tilted by
$45^\circ$ in the $xz$ plane, compared to $q=0.697$ for the zero-EFG
reference at the same linewidth.  In other words, the aligned D-center
spectra are almost as distinct as the zero-EFG reference, while tilting
the field reduces the distinction.  The angular curves are calculated
with the same parameters, varying the field angle in $2^\circ$ steps.

These spectra describe one defect configuration and one orientation
relative to the magnetic field at a time.  If several configurations or
orientations are present, the measured change after nuclear excitation
combines their contributions, with a weight for each class that is
given by (i) its abundance, (ii) the fraction of its nuclei excited by
the laser, and (iii) the sensitivity of the readout to its electronic
spectrum.  Within a given class, the response also depends on which
nuclear transition the laser addresses (Sec.~\ref{sec:s_selected}).

\begin{figure*}[t]
\includegraphics[width=\textwidth]{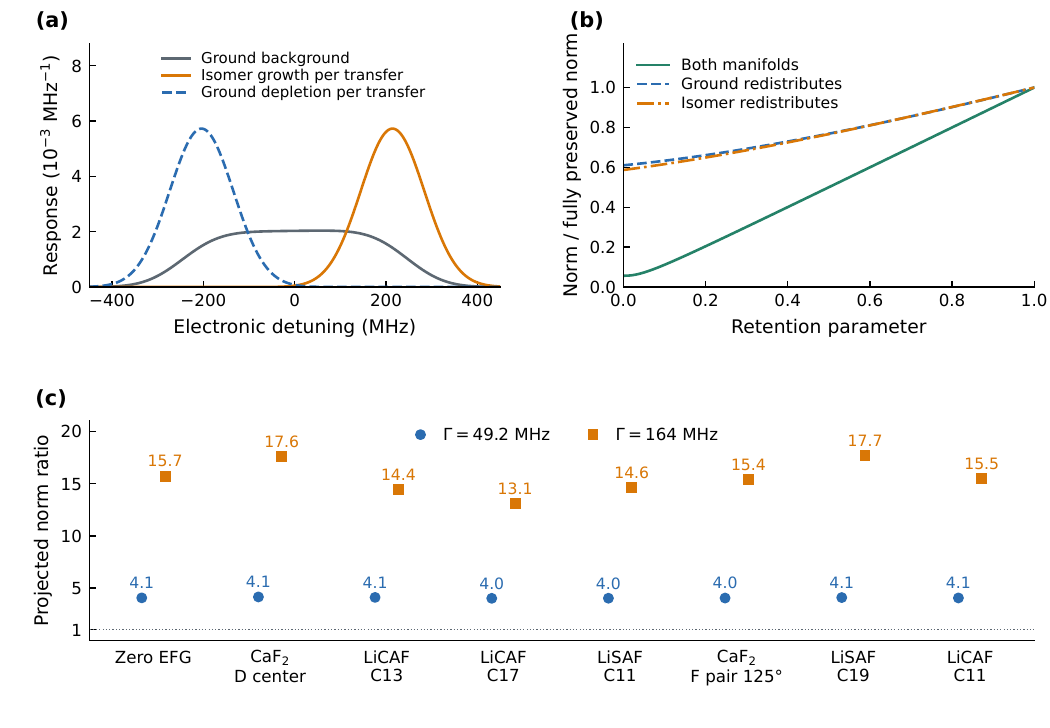}
\caption{Electronic response to selective nuclear preparation.
(a) Ground-state background and the magnitudes of isomer growth
and ground-state depletion per transferred nucleus for zero EFG at
an electronic FWHM of 164 MHz. All profiles use a common
matrix-element normalization. The net spectral change is the
difference between the growth and depletion profiles multiplied
by the transferred fraction.
(b) Projected response norm for the D-center EFG at 164-MHz FWHM
as the ground-state sublevels, the isomer sublevels, or both
redistribute, as a function of the retention parameter of
Eqs.~(\ref{eq:s_retentiong}) and (\ref{eq:s_retentionm}). The norm is
given relative to fully preserved preparation.
(c) Ratio of the projected response norms for fully preserved and
fully redistributed populations for the indicated EFGs and linewidths.
The projection in (b,c) allows the overall ground-state amplitude
to vary and assumes independent noise of equal variance. In all
panels, only the lower electronic branch is populated.}
\label{fig:s_selected}
\end{figure*}

\section{Selective nuclear preparation and sublevel retention}
\label{sec:s_selected}

\subsection{Excitation and electronic response}

Which nuclear populations the laser prepares depends on the transitions
addressed by its frequency and polarization.  In the weak, incoherent
one-photon limit, the relative rate from ground-manifold eigenstate $a$
to isomer eigenstate $b$ is
\begin{equation}
R_{ba}\propto p_{\mathrm g,a}
\left|\langle\mathrm m,b|
\bm\epsilon_B\cdot\bm T^{(1)}|\mathrm g,a\rangle\right|^2
L_{\mathrm{exc}}(\nu_L-\nu_{ba}),
\label{eq:s_rate}
\end{equation}
where $p_{\mathrm g,a}$ is the initial population of state $a$,
$\bm\epsilon_B$ is the optical magnetic-field polarization, and
$\bm T^{(1)}$ is the nuclear M1 operator tensored with the identity on
the electron, with nuclear matrix elements proportional to
$\langle I_{\mathrm g}m_{\mathrm g};1q|I_{\mathrm m}m_{\mathrm m}\rangle$
and one reduced matrix element common to all cases.  Each transition is
weighted by the peak-normalized Lorentzian
$L_{\mathrm{exc}}(\delta)=[1+4\delta^2/\Gamma_{\mathrm{exc}}^2]^{-1}$
with $\Gamma_{\mathrm{exc}}=0.1$ MHz, i.e. this width sets how
selectively the laser addresses the nuclear transitions, and nuclear
transitions that share the laser frequency all contribute to the
population transfer according to their excitation rates.  The electronic
linewidth only enters later, when the microwave spectra are constructed.

For two-photon excitation, the same procedure would use, in place of the
one-photon M1 matrix element, the amplitude for absorbing a pair of
photons, which the effective two-photon operator gives for each pair of
ground-state and isomer sublevels.  Its dependence on the polarizations
of the two photons then determines which transitions are allowed and how
strongly they are driven, and the excitation profile is evaluated at the
detuning of the sum of the two photon frequencies from the nuclear
transition frequency.

For main text Fig.~\ref{fig:resolvability}(d,e) and
Fig.~\ref{fig:s_selected}, the initial state has equal populations in
the six ground-state sublevels of the lower electronic branch and an
empty upper branch, which fixes the electronic polarization
independently of the nuclear branch selected by the laser.  For each EFG
with $\bm B\parallel z$, we consider a longitudinal polarization, two
transverse linear polarizations, and both circular polarizations of the
optical magnetic field.

Summing, at a given laser frequency and polarization, the rates out of
each ground state and into each isomer state gives the relative
depletion and growth of the corresponding populations and, after the
depletion weights $\bm w_{\mathrm g}$ and the growth weights
$\bm w_{\mathrm m}$ have been normalized separately, the population
change per transferred nucleus is
\begin{equation}
\bm c=(-\bm w_{\mathrm g},\bm w_{\mathrm m}),
\qquad
\sum_a c_{\mathrm g,a}=-1,\quad
\sum_b c_{\mathrm m,b}=1.
\label{eq:s_population}
\end{equation}

These population changes are converted into a spectrum by calculating
the microwave response of each state, with the squared matrix elements
averaged over the same two transverse polarizations as in
Sec.~\ref{sec:s_efg}.  Since the squared matrix element of either
transverse spin component is $1/4$ for a pure $S=1/2$ spin flip, we
multiply all transition strengths by four, so that the integrated
response of this reference transition is unity.  The spectral change
$d(\nu)$ per transferred nucleus is then the sum of the sublevel spectra
weighted by their coefficients in $\bm c$, the positive coefficients
adding the response of the populated isomer sublevels and the negative
ones subtracting the response lost from the depleted ground-state
sublevels.  In the weak-excitation limit, this change is linear in the
transferred fraction $\delta f$ and given by $\delta f\,d(\nu)$, and
using the same normalization for the selected and redistributed
populations allows us to compare the two responses at the same
transferred fraction.

A nuclear branch that couples only weakly to the laser at the chosen
polarization can still produce a large electronic response per
transferred nucleus, but at fixed laser intensity and interrogation time the weak coupling limits the fraction transferred, so that the total change in the electronic
spectrum can be small.  We therefore rank the branches by
$F\|d_\perp\|_2$, where $F$ is the sum of the relative rates in
Eq.~(\ref{eq:s_rate}) and $\|d_\perp\|_2$ is the norm of the
per-transfer response after fitting the overall ground-state amplitude.
Since $F$ is proportional to the transferred fraction in the
weak-excitation limit (at fixed optical intensity and interrogation
time), this product ranks the distinguishable signals expected under the
same excitation conditions, and we maximize it over branches with
$F\geq10^{-3}$.  The selected values of $F$, between $0.10$ and $0.11$,
are relative excitation weights in the common M1 normalization, i.e.
obtaining the absolute transferred fraction would also require the
optical intensity, the interaction time, and the nuclear transition
strength.

For complete redistribution, the weights are $w_{\mathrm g,a}=1/6$ and
$w_{\mathrm m,b}=1/4$, with the same electronic occupation and
matrix-element scale.  With preserved populations, on the other hand,
growth and depletion remain concentrated in the features associated with
the addressed branch, and there is less of the cancellation that occurs
when both changes are spread over similar broadened multiplet envelopes.  After fitting the overall ground-state amplitude,
the response norm for preserved populations is about four times the
redistributed value at an electronic FWHM of 49.2 MHz and 13--18 times
the redistributed value at 164 MHz [Fig.~\ref{fig:s_selected}(c)], the larger ratio
at the larger linewidth reflecting the fact that broadening makes the
two redistributed envelopes more alike, so that more of the
redistributed response cancels.  With independent noise of equal
variance, these ratios are the gains in signal-to-noise ratio for
estimating the same transferred fraction, i.e. they give how much
selective nuclear preparation (assuming that the sublevel populations
are preserved) improves the signal-to-noise ratio compared to complete
redistribution.

Compared to the selected zero-EFG case, the selected nonzero-EFG cases
give 0.93--1.00 times the response per transfer. Weighting each response by its own excitation factor $F$ gives ratios of 0.86--1.00. The advantage of selective preparation persists in these examples with
substantial quadrupole coupling.

\subsection{Ground-state background and sublevel retention}

The readout samples the entire ground-state spectrum, including the
components that the laser does not deplete
[Fig.~\ref{fig:s_selected}(a)].  In this zero-EFG example, the laser
transfers population mainly from the ground-state sublevel labeled
$m_{I,\mathrm g}=-5/2$ to the isomer sublevel labeled
$m_{I,\mathrm m}=-3/2$ in the high-field basis. This transfer depletes the
ground-state electronic line near $\nu_{\mathrm e}-205$ MHz and
increases the isomer signal near $\nu_{\mathrm e}+213$ MHz.  Since a
ground-state component at $\nu_{\mathrm e}+205$ MHz lies close to this
isomer feature, variations in its amplitude can obscure the response to
population transfer.

To quantify how much of the response survives a fit that includes such
background variations, we consider a sampled detector response $\bm X$
and write $\bm d=\partial\bm X/\partial f$ for its derivative with
respect to the transferred fraction, $\bm C$ for the noise covariance,
and $\bm U$ for the matrix whose columns contain the derivatives of
$\bm X$ with respect to the fitted background parameters.  After fitting
those parameters, the information on $f$ is
\begin{equation}
\begin{split}
\mathcal I_f={}&\bm d^{\mathsf T}\bm C^{-1}\bm d\\
&-\bm d^{\mathsf T}\bm C^{-1}\bm U
(\bm U^{\mathsf T}\bm C^{-1}\bm U)^+
\bm U^{\mathsf T}\bm C^{-1}\bm d ,
\end{split}
\label{eq:s_information}
\end{equation}
where $+$ denotes the pseudoinverse, and for complex transmission the
real vector $\bm X$ is formed by stacking the measured quadratures.

In the main spectral comparison, the noise is independent with equal
variance, $\bm C=\sigma^2\bm I$ (where $\bm I$ is the identity matrix),
and a single amplitude is fitted for the entire ground-state spectrum,
leaving the projected response $d_\perp$.  Each additional fitted
background parameter, however, can absorb part of the response.  When
the six ground-state sublevel amplitudes are fitted independently, the
projected norm at 164 MHz falls to 1.4--4.4\% of its value with a single
ground-state amplitude for the cases examined (unconstrained variations
of individual ground-state lines would thus remove most of the
distinguishable response).  Such background variations can be
constrained in an experiment by resonance, timing, and field controls.
Note that the noise from unaddressed centers, after subtraction of their
mean contribution, is included in $\bm C$.

To examine how redistribution affects the signal, we interpolate
between the laser-prepared and uniform weights, separately for the two
nuclear manifolds,
\begin{align}
\bm w_{\mathrm g}(r_{\mathrm g})
&=r_{\mathrm g}\bm w_{\mathrm g}
 +(1-r_{\mathrm g})\bm 1/6,
\label{eq:s_retentiong}\\
\bm w_{\mathrm m}(r_{\mathrm m})
&=r_{\mathrm m}\bm w_{\mathrm m}
 +(1-r_{\mathrm m})\bm 1/4.
\label{eq:s_retentionm}
\end{align}
Here $\bm 1$ is a vector of ones of the appropriate dimension, and for
either manifold $r_n=1$ corresponds to full retention of the prepared
sublevel weights within the lower electronic branch and $r_n=0$ to
complete redistribution within that branch.  The change of the response
when one or both manifolds redistribute is shown in
Fig.~\ref{fig:s_selected}(b).

This parameterization interpolates between the prepared and uniform sublevel weights without specifying how the populations relax. The time dependence of $r_{\mathrm g}$ and $r_{\mathrm m}$ can be obtained from a population-dynamics model or from measurements.  The electronic
polarization and the number of surviving isomers enter separately, and
together these quantities set the population weights of the electronic
transitions at the time of readout.  In Sec.~\ref{sec:s_microwave},
these weights are used to calculate the change in the transmission of
the microwave resonator, assuming that the electronic spins reach
thermal equilibrium within each nuclear projection before readout and
comparing the transmission for preserved and fully redistributed nuclear
populations at the same transferred fraction.

\section{Microwave transduction and the resonator example}
\label{sec:s_microwave}

\subsection{Susceptibility and transmission}

The resonator detects the spin response through changes in the
amplitude and phase of its transmission. In the weak-drive limit, the spin susceptibility adds the following term to the denominator of
Eq.~(\ref{eq:s_transmission}):
\begin{equation}
\Sigma(\omega)=\sum_j
\frac{|g_j|^2w_j}{\gamma_{2,j}-i(\omega-\omega_j)},
\label{eq:s_susceptibility}
\end{equation}
with frequencies and rates in angular-frequency units.  For each
transition at $\omega_j$, $g_j$ contains the local vacuum magnetic field
and the electronic transition matrix element, $\gamma_{2,j}=1/T_{2,j}$
is the homogeneous coherence decay rate, and $w_j$ is the population of
the lower state minus that of the upper state, with the sum running over
the distribution of spin positions, transition frequencies, and
orientations.

For a resonator coupled symmetrically to the two propagation directions
of a through feedline, the notch transmission is
\begin{equation}
S_{21}(\omega)=1-\frac{\kappa_{\mathrm e}/2}
{\kappa_{\mathrm c}/2-i(\omega-\omega_{\mathrm c})+\Sigma(\omega)}.
\label{eq:s_transmission}
\end{equation}
Here $\kappa_{\mathrm c}=\kappa_{\mathrm i}+\kappa_{\mathrm e}$ is the
bare resonator energy decay rate, with $\kappa_{\mathrm i}$ the internal
decay rate and $\kappa_{\mathrm e}$ the total external decay rate into
both feedline directions, and the corresponding quality factors satisfy
$Q_{\mathrm L}^{-1}=Q_{\mathrm i}^{-1}+Q_{\mathrm{ext}}^{-1}$.
In the denominator, the real part of $\Sigma(\omega)$ adds to the bare
amplitude damping term $\kappa_{\mathrm c}/2$ (i.e. half the bare energy
decay rate), so that, for weak spin loading, it broadens the resonance,
whereas the imaginary part shifts its frequency.
A fit to the measured transmission can also include the cable phase and
an impedance asymmetry. Hyperfine-resolved transmission and
spin-induced loading have already been observed with Nb resonators
\cite{SM-Schuster2010,SM-Malissa2013}.

For a thermally equilibrated transition, the absorption weight is the
difference between the Boltzmann populations, e.g. an isolated
$S=1/2$ transition has the polarization
$P=\tanh[h\nu/(2k_{\mathrm B}T)]$, and if all electron--nuclear states
are equally occupied, the population difference (and hence the linear
absorption) vanishes.  At each probe frequency,
Eq.~(\ref{eq:s_susceptibility}) weights the transitions by their
couplings and detunings. Together with the resonator response in Eq.~(\ref{eq:s_transmission}), this weighting accounts for the overlap of neighboring
electronic lines in the CW measurement.  In the Lorentzian ensemble model
used below, the effective component width also includes the spread of
transition frequencies, so that the homogeneous $T_2$ has to be
determined by an independent measurement.

\subsection{Nuclear populations and electronic line shapes}

For the zero-EFG example of main text Fig.~\ref{fig:device}, we use
the leading high-field line positions with $A_{\mathrm g}=82$ MHz and
$A_{\mathrm m}=-1.73A_{\mathrm g}$, i.e. ground-state components offset
from $\nu_{\mathrm e}$ by $\pm41$, $\pm123$, and $\pm205$ MHz and isomer
components offset by approximately $\pm71$ and $\pm213$ MHz, each with a
Lorentzian line shape of electronic FWHM $\Gamma_{\mathrm e}=12.3$ MHz.
The laser drives the one-photon M1 branch
$m_{I,\mathrm g}=3/2\rightarrow m_{I,\mathrm m}=1/2$ within one
electronic branch, which reduces the ground-state line at
$\nu_{\mathrm e}+123$ MHz and increases the isomer line near
$\nu_{\mathrm e}-71$ MHz.  This inner isomer line is used for readout
since it lies between two ground-state components.

We assume that the electronic populations equilibrate within each
nuclear projection before detection.  If the nuclear projections are
preserved, the ground-state weights after transfer are
$1/6-p_{\mathrm m}\delta_{a,a_0}$, with $a_0$ the addressed ground-state
sublevel, and the selected isomer sublevel has weight $p_{\mathrm m}$,
whereas in the fully redistributed comparison the same populations are
spread uniformly within each nuclear manifold, i.e.
$(1-p_{\mathrm m})/6$ for each ground-state sublevel and
$p_{\mathrm m}/4$ for each isomer sublevel.

At 6 GHz and 2 K, the thermal electronic polarization is $P=0.072$, and
we use this value for all nearby components since the polarization
varies little over their frequency range.  The transferred fraction is
set to $p_{\mathrm m}=10^{-3}$, i.e. one excited nucleus in a thousand within the addressed class (in the weak-excitation regime, this puts the
calculated transmission change on an absolute scale).  Since the
addressed ground-state nuclear sublevel initially contains one sixth of
the population, only $0.6\%$ of it is depleted.  In an experiment, the
fraction will depend on the laser intensity, its spectral overlap with
the nuclear transition, the interrogation time, and relaxation before
readout (cf. Sec.~\ref{sec:s_isomer_preparation} for estimates of what
direct 148-nm excitation can prepare for given irradiances, linewidths,
and interrogation times).  Both isomer growth and ground-state depletion
scale with $p_{\mathrm m}$ for fixed sublevel distributions, and
$\Delta S_{21}$ scales by the same factor as long as the resulting change
in spin loading is small compared to the resonator linewidth;
$p_{\mathrm m}=10^{-4}$, for instance, would give one tenth of the
calculated transmission change.  If the change in spin loading is appreciable compared with the resonator linewidth, we instead calculate the transmission from Eq.~(\ref{eq:s_transmission}) with the resulting
populations.

\begin{figure*}[t]
\includegraphics[width=\textwidth]{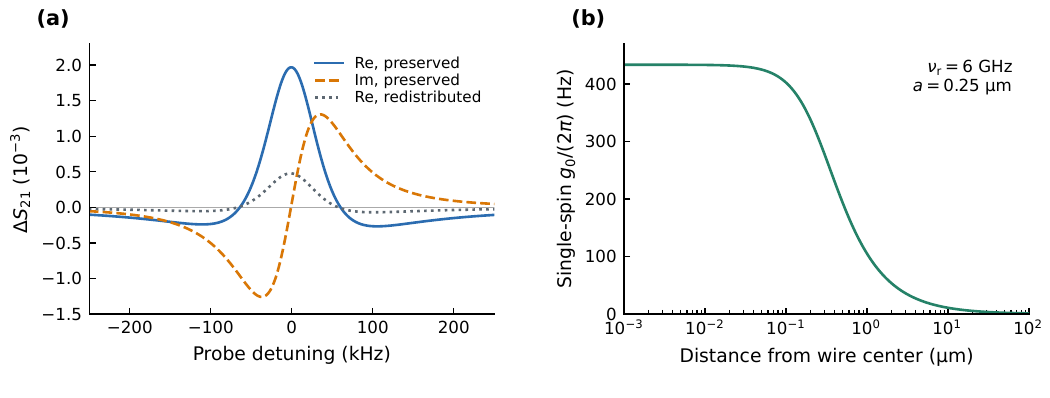}
\caption{Numerical support for main text Fig.~\ref{fig:device}.
(a) Absolute differential transmission for $p_{\mathrm m}=10^{-3}$,
unit active fraction, and thermal electronic populations. The real
and imaginary parts are shown for preserved nuclear sublevel
populations. The redistributed curve shows the real part at the same
total transferred fraction.
(b) Single-spin coupling in the softened-wire model of
Eq.~(\ref{eq:s_wire}). Table~\ref{tab:s_resonator} lists the
model parameters.}
\label{fig:s_resonator}
\end{figure*}

\subsection{Spatial coupling and parameters}

The collective coupling is obtained by weighting the population at each
point of the implanted layer with the squared local coupling, which for
an isomer line $j$ in a sheet with implanted areal density $\Phi$ gives
\begin{equation}
G_j^2=\Phi\int dA\,|G_0(\bm r)|^2
y(\bm r)p_{\mathrm m}(\bm r)w_{\mathrm m,j}(\bm r)P_j(\bm r),
\label{eq:s_collective}
\end{equation}
where $G_j=g_{\mathrm{ens},j}/(2\pi)$ and $G_0=g_0/(2\pi)$ are in
ordinary frequency units.  The local areal density of Th nuclei in the
class addressed by the measurement is $\Phi y(\bm r)$, with $y(\bm r)$
the fraction of implanted Th nuclei at $\bm r$ that are associated with
the relevant defect configuration, charge state, and crystallographic
orientation.  Within this class, $p_{\mathrm m}(\bm r)$ is the fraction
transferred to the isomer and $w_{\mathrm m,j}(\bm r)$ the fraction of
those isomers in the nuclear sublevel that contributes to line $j$,
while $P_j(\bm r)$ accounts for the electronic spin polarization of that
transition.  The selected isomer component has $w_{\mathrm m,j}=1$ for
preserved preparation and $w_{\mathrm m,j}=1/4$ after complete
redistribution, and for the ground-state lines we use the corresponding
populations of the preceding subsection.  The spatial overlap between
excitation and readout is then set by where these populations coincide
with a large transverse microwave field in $G_0(\bm r)$.

For the illustrative resonator, we take an effective mode impedance
$Z=50~\Omega$ at $\nu_{\mathrm r}=6$ GHz, giving $L_{\mathrm{eff}}=Z/\omega_{\mathrm r}$. The zero-point current
and the single-spin coupling at a lateral distance $x$ from the conductor
center are
\begin{align}
I_{\mathrm{zpf}}&=\omega_{\mathrm r}\sqrt{\frac{\hbar}{2Z}},
\label{eq:s_current}\\
G_0(x)&=\frac{g\mu_{\mathrm B}}{2h}
\frac{\mu_0I_{\mathrm{zpf}}}{2\pi\sqrt{x^2+a^2}}.
\label{eq:s_wire}
\end{align}
The factor $1/2$ comes from the transverse spin matrix element.  The
static field is taken along the conductor, so that the modeled microwave
field is transverse to it, and the parameter $a=0.25~\mu$m regularizes
the wire field near the conductor, representing both its finite width
and its separation from the implanted sheet.  For a uniform current over
a length $\ell=1.5$ mm and a sheet width $W=2/3$ mm, the resulting
$1~\mathrm{mm}^2$ footprint contains $10^{11}$ nuclei at
$\Phi=10^{13}~\mathrm{cm}^{-2}$.

\begin{table}[t]
\caption{Parameters used to calculate the resonator transmission.
The quality factors refer to the bare resonator at the assumed
operating temperature and magnetic field.}
\label{tab:s_resonator}
\begin{ruledtabular}
\begin{tabular}{ll}
Quantity & Value\\
\hline
Resonator frequency $\nu_{\mathrm r}$ & 6 GHz\\
Temperature & 2 K\\
$Q_{\mathrm i}=Q_{\mathrm{ext}}$ & $10^5$\\
Bare loaded $Q_{\mathrm L}$ & $5\times10^4$\\
Bare FWHM $\Delta\nu_{\mathrm r,0}$ & 120 kHz\\
Mode impedance $Z$ & $50~\Omega$\\
Effective inductance $L_{\mathrm{eff}}$ & 1.33 nH\\
Active length $\ell$, sheet width $W$ & 1.5 mm, $2/3$ mm\\
Field regularization $a$ & $0.25~\mu$m\\
Implanted sheet density $\Phi$ & $10^{13}~\mathrm{cm}^{-2}$\\
Active fraction $y$ & 1\\
Transferred fraction $p_{\mathrm m}$ & $10^{-3}$\\
Electronic Lorentzian FWHM & 12.3 MHz\\
Electronic polarization $P$ & 0.072
\end{tabular}
\end{ruledtabular}
\end{table}

These parameters give $I_{\mathrm{zpf}}=38.7$ nA and
$G_0(0) = 433$ Hz.  To express the collective coupling in terms of
$G_0(0)$, we weight the implanted nuclei by $|G_0(x)/G_0(0)|^2$ and
integrate this weight over the sheet, which gives the effective number
\begin{equation}
N_B=2\Phi\ell a\arctan[W/(2a)]
=1.18\times10^8.
\label{eq:s_weighted_number}
\end{equation}
For spatially uniform population factors, this gives
$G_j^2=G_0(0)^2N_By p_{\mathrm m}w_{\mathrm m,j}P$.  The effective number
$N_B$ is the number of nuclei at the peak coupling $G_0(0)$ that would
give the same summed squared coupling as the whole implanted sheet.  It
amounts to about $0.12\%$ of the total implant (most implanted nuclei lie
far enough from the conductor to couple much more weakly than the nuclei
directly beneath it).  For a fabricated device, the field in
Eq.~(\ref{eq:s_collective}) would be calculated from the conductor and
return paths, the separation from the implant, and the resonator mode
impedance.  The product $y(\bm r)p_{\mathrm m}(\bm r)$ then gives the
fraction of implanted nuclei at each position that belong to the
addressed defect class and are transferred to the isomer, and the
strongest contribution comes from positions where this fraction and the
microwave coupling are both large.

For the parameters of Table~\ref{tab:s_resonator}, preserving the
laser-prepared sublevel populations gives a peak
$\mathrm{Re}\,\Delta S_{21}$ of about $2\times10^{-3}$ in the
differential transmission calculated in the next subsection
[Fig.~\ref{fig:s_resonator}(a)].  If only $1\%$ of the implanted Th
belongs to the addressed defect class, the peak falls to about
$2\times10^{-5}$ for the same transferred fraction within that class and
the same spatial overlap.  In the two cases, a signal-to-noise ratio of
five would require the rms uncertainty of the averaged transmission
difference to be below about $4\times10^{-4}$ and $4\times10^{-6}$,
respectively.

The loading by the selected isomer line can also be expressed as a
change in the resonator linewidth, using the on-resonance value of
Eq.~(\ref{eq:s_linewidth}) below.  At 2~K and $p_{\mathrm m}=10^{-3}$,
the selected isomer line adds about 0.5~kHz to the resonator linewidth
at unit active fraction and about 5~Hz at $1\%$ active fraction.  For
comparison, De Graaf \textit{et al.} reported a precision of about
$0.1\%$ in tracking the loss rate of a superconducting resonator on
millisecond timescales, and used the same method for EPR measurements
\cite{SM-deGraaf2014LossReadout}.  For the bare linewidth of 120~kHz used
here, the same fractional precision would correspond to about 120~Hz,
i.e. below the predicted broadening at unit active fraction, whereas the
$1\%$ case at 2~K would require a finer loss resolution.

The signal at $1\%$ active fraction can be increased by cooling: at
6~GHz, lowering the electronic spin temperature from 2~K to 300~mK
raises the thermal polarization from 0.072 to 0.45, and if the laser
also transfers a fraction $p_{\mathrm m}=5\times10^{-3}$ within the
addressed class, with the prepared sublevel populations preserved, the
calculated broadening rises to about 160~Hz for the geometry and
linewidths of Table~\ref{tab:s_resonator}.  This is comparable to the
120-Hz scale obtained above from the published fractional loss
precision.  Note that a signal-to-noise ratio of five would require an
rms uncertainty of about 32~Hz in the linewidth difference measured
after optical interrogation.

\subsection{Differential transmission}

The linewidth estimates above refer to the broadening by the selected
isomer line on resonance.  How this broadening appears in the
transmission depends on the spin response over the whole range of probe
frequencies, i.e. on the spin susceptibility (its absorptive part
broadens the resonance and its dispersive part shifts the center
frequency).  The strength of each line in the susceptibility follows
from the spatial overlap and population weights in
Eq.~(\ref{eq:s_collective}), and we therefore use $(2\pi G_j)^2$ in the
numerator of Eq.~(\ref{eq:s_susceptibility}) for line $j$, the factor
$2\pi$ converting $G_j$ from ordinary to angular
frequency.

For an electronic line centered at $\nu_j$ with a Lorentzian halfwidth
$\gamma_{\mathrm e}=\Gamma_{\mathrm e}/2$ and weak spin loading, the
susceptibility can be evaluated at the resonator frequency
$\nu_{\mathrm r}$, and at a detuning $\delta=\nu_{\mathrm r}-\nu_j$ the
increase in the resonator FWHM and the shift of its center frequency
are, respectively,
\begin{align}
\delta\Delta\nu_{\mathrm r}
&=\frac{2G_j^2\gamma_{\mathrm e}}{\delta^2+\gamma_{\mathrm e}^2},
\label{eq:s_linewidth}\\
\delta\nu_{\mathrm r}
&=\frac{G_j^2\delta}{\delta^2+\gamma_{\mathrm e}^2}.
\label{eq:s_shift}
\end{align}

On resonance, the added width is $2G_j^2/\gamma_{\mathrm e}$.  For unit
active fraction and $p_{\mathrm m}=10^{-3}$, the selected isomer line has
$G_j=39.9$~kHz and adds about 517~Hz to the resonator FWHM if the
laser-prepared populations are preserved.  After complete
redistribution, the same isomer population is spread equally over four
nuclear sublevels and only one quarter of it contributes to the selected
line, so that, since $G_j^2$ is proportional to this population, the
coupling falls to $19.9$~kHz and the added width to 129~Hz.  Note that
this factor of four describes the loading from the selected line alone,
i.e. it is a different quantity from the ratios of response norms in
Sec.~\ref{sec:s_selected}, which refer to the full spectrum and also
depend on how the lines overlap and on which ground-state sublevels are
depleted.

The differential transmission includes the response of all six
ground-state and four isomer components.  The reference transmission is
first calculated from Eq.~(\ref{eq:s_transmission}) with the populations
before nuclear excitation and, since the ground-state spins already load
the resonator at this stage, the bare cavity frequency is chosen such
that the loaded reference resonance coincides with the selected isomer
line.  At this cavity setting, the transmission after excitation is
calculated for each of the two sublevel distributions, and subtracting
the reference curve gives $\Delta S_{21}$, which is shown on an absolute
scale in Fig.~\ref{fig:s_resonator}(a).  In main text
Fig.~\ref{fig:device}(c), all curves are divided by the peak
magnitude of the response for the preserved distribution,
$\max_\nu|\Delta S_{21}^{\mathrm{selected}}(\nu)|$.

\section{Estimates of the prepared isomer population}
\label{sec:s_isomer_preparation}

\subsection{Radioactive feeding}

For the isomer-rich sample discussed in the Outlook of the main text,
we estimate the isomer population fed by the decay chain
$^{229}$Fr $\rightarrow$ $^{229}$Ra $\rightarrow$ $^{229}$Ac
$\rightarrow$ \Th{} of implanted precursors, for a 10-min implantation
at constant rate with a fluence of $10^{13}~\mathrm{cm}^{-2}$ over a
circular spot of 1~mm diameter, i.e. $7.85\times10^{10}$ implanted
precursors assuming full retention.  We use a beam composition of $1.1\%$
$^{229}$Fr and $98.9\%$ $^{229}$Ra, representative of the Ra-dominated beam reported in Ref.~\cite{SM-Pineda2025}. The half-lives
of $^{229}$Fr, $^{229}$Ra, and $^{229}$Ac are 50.2~s, 4.0~min, and
62.7~min, respectively.

With $J_i$ the implantation rate of isotope $i$ and
$\lambda_i=\ln(2)/T_{1/2,i}$ its decay constant, the populations follow
\begin{align}
\dot N_{\mathrm{Fr}} &= J_{\mathrm{Fr}}
                      -\lambda_{\mathrm{Fr}}N_{\mathrm{Fr}},\\
\dot N_{\mathrm{Ra}} &= J_{\mathrm{Ra}}
                      +\lambda_{\mathrm{Fr}}N_{\mathrm{Fr}}
                      -\lambda_{\mathrm{Ra}}N_{\mathrm{Ra}},\\
\dot N_{\mathrm{Ac}} &= \lambda_{\mathrm{Ra}}N_{\mathrm{Ra}}
                      -\lambda_{\mathrm{Ac}}N_{\mathrm{Ac}},\\
\dot N_{\mathrm{m}} &= b\lambda_{\mathrm{Ac}}N_{\mathrm{Ac}}
                     -\lambda_{\mathrm{m}}N_{\mathrm{m}},\\
\dot N_{\mathrm{Th}} &= \lambda_{\mathrm{Ac}}N_{\mathrm{Ac}}.
\end{align}
Here $b=0.14$ is the conservative isomer-feeding probability adopted
from the range discussed in Ref.~\cite{SM-Kraemer2023} and
$\lambda_{\mathrm m}$ is the isomer decay constant.  All populations are
initially zero, both implantation rates vanish after beam-off, and the
isomer fraction is defined as $f_{\mathrm m}=N_{\mathrm m}/N_{\mathrm{Th}}$,
where $N_{\mathrm{Th}}=N_{\mathrm g}+N_{\mathrm m}$ counts the thorium
already formed.

For reference isomer half-lives of 437~s and 670~s, based on the
reported lifetimes in \CaF{} and MgF$_2$, respectively
\cite{SM-Tiedau2024,SM-Kraemer2023}, the isomer fraction at beam-off is
$11$--$12\%$.  The isomer number peaks 29--36~min later at
$(0.93$--$1.32)\times10^9$, when the fraction has dropped to
$4.5$--$5.2\%$, and one hour after beam-off the fraction is
$2.0$--$3.1\%$.  The quoted ranges span the two reference half-lives.
Note that the fraction falls after beam-off even while the isomer number
is still rising, since the thorium already formed (the denominator of
$f_{\mathrm m}$) continues to accumulate.  Within the electronic
sensing class, the fraction will also depend on which defects form and
how long they retain the isomer.

\subsection{Direct one-photon excitation}

We next estimate the fraction that direct one-photon excitation near
148~nm can transfer into the branch used in the resonator example, i.e.
the $m_{I,\mathrm g}=3/2\rightarrow m_{I,\mathrm m}=1/2$ branch of main
text Fig.~\ref{fig:device}, for which the squared M1
Clebsch--Gordan coefficient is $C^2=2/5$.  With the electron in thermal
equilibrium at 2~K before excitation and equal populations in the six
nuclear ground-state sublevels, the initial fraction in the addressed
state of the lower electronic branch is $p_a=(1+P)/12\simeq 0.089$, with
the polarization $P$ of Sec.~\ref{sec:s_microwave}.

In the weak-excitation limit, a Lorentzian excitation profile with
effective FWHM $\Delta\nu_{\mathrm{eff}}$ gives the on-resonance
excitation rate $R_a$ per nucleus in the addressed state,
\begin{equation}
R_a=\frac{\Omega_a^2}{2\pi\Delta\nu_{\mathrm{eff}}},
\qquad
\Omega_a^2=\frac{3n\lambda_0^3\Gamma_0 C^2\chi I}{2\pi hc}.
\end{equation}
Here $I$ is the irradiance inside the dielectric, $n=1.585$,
$\lambda_0=148.4$~nm, and $\Gamma_0=4.0\times10^{-4}~\mathrm{s}^{-1}$
is the vacuum M1 decay rate \cite{SM-Tiedau2024,SM-Kraemer2026Nanophotonic}.
For a linearly polarized optical magnetic field transverse to the static
field, the polarization factor is $\chi=1/2$, since half of its
intensity drives the selected circular component.

Starting with no isomers, excitation for a time $t$ followed by a
delay $t_{\mathrm d}$ gives the local fraction
\begin{equation}
p_{\mathrm m}(t,t_{\mathrm d})
=p_aR_a\tau\bigl(1-e^{-t/\tau}\bigr)e^{-t_{\mathrm d}/\tau},
\end{equation}
where $\tau$ is the isomer population lifetime.  For a Gaussian beam of
1-mm $1/e^2$ intensity diameter, 95\% entrance transmission, and
$\tau=630$~s, incident powers of $5$ and $25~\mu$W give peak incident
irradiances of $1.3$ and $6.4~\mathrm{mW\,cm^{-2}}$, respectively (the lower power is that delivered to a bulk \CaF{} crystal in Ref.~\cite{SM-Huang2026}, the higher one a development scenario).  For an
effective nuclear linewidth of 30~kHz, the calculated beam-center
fractions after 10~s are $5.7\times10^{-5}$ and $2.8\times10^{-4}$,
respectively, and for 100~kHz they are $1.7\times10^{-5}$ and
$8.5\times10^{-5}$.  Note, however, that these are local values at the
beam center for the addressed defect class, whereas the readout signal
of Sec.~\ref{sec:s_microwave} depends on the transferred fraction
averaged over the implanted layer with the weights of
Eq.~(\ref{eq:s_collective}).

\end{document}